\documentclass[aps,prb,reprint,amsmath,amssymb,floatfix]{revtex4-2}
\usepackage{bm}
\usepackage{graphicx}
\usepackage[hidelinks]{hyperref}
\newcommand{\rl}[1]{\langle r^{#1}\rangle}

\begin{document}

\title{\textit{Ab initio} crystal-field theory of the 4f anisotropy with a magnetic 4f core: method and test on RCo\texorpdfstring{$_5$}{5}}
\author{V.~P.~Antropov}
\affiliation{Ames National Laboratory, Ames, Iowa 50011, USA}
\date{\today}

\begin{abstract}
In rare-earth magnets the 4f shell often makes the largest contribution to the magnetocrystalline anisotropy. The calculation of this contribution requires the many-electron states of the shell in the crystal field and in the exchange field of the transition-metal sublattice. We obtain both fields from ground-state density-functional calculations with magnetic 4f-core pseudopotentials and use them in a single-ion crystal-field model. The 4f shell is kept in the core with a fixed occupation and spin moment, and its spin acts on the valence electrons through the exchange--correlation potential. The same calculations give the total energies of competing structures and magnetic states, so the anisotropy can be included in searches for stable rare-earth magnets. The two fields split and mix the $4f^n$ multiplets. Thermal averaging over these levels gives the temperature dependence of the 4f magnetization and anisotropy, which ground-state calculations alone cannot provide. The crystal field requires f projectors in the pseudopotentials and the 4f function of the free ion. In first order with a gradient-corrected functional both the crystal field and the exchange field are too strong. Screened exchange between the 4f shell and the valence electrons weakens the crystal field, and hybridization of the 4f states reduces the exchange field of the heavy rare earths. With these corrections the model gives the observed low-temperature easy direction for all RCo$_5$ compounds studied and describes their spin reorientations without parameters fitted to these compounds. The pseudopotential crystal field agrees with all-electron calculations when the valence states are orthogonal to the 4f shell. We test the model against all-electron total energies with the 4f electrons in the valence, for the moment along $c$ and along two directions in the basal plane. In these calculations a potential on the 4f orbitals of the Hund's-rule determinant, introduced here as a term of the energy functional, holds the shell in this state. For the heavy rare earths these energies confirm the crystal field of the model and show no large in-plane hybridization term. For the light rare earths they give a large in-plane term, as NdCo$_5$ requires, and an axial field stronger than that of the model. The axial crystal field of the light rare earths remains the least certain quantity. The model uses the many-electron states of the 4f shell, including the mixing of $J$ multiplets by the exchange field. For SmCo$_5$ and NdCo$_5$ we follow the levels as the Co magnetization rotates and compare their spacings with neutron excitation energies. In NdCo$_5$ the lowest levels lie closer together along $c$ than in the basal plane. Their thermal occupation weakens the Nd preference for the plane and allows the Co anisotropy to rotate the moment toward $c$.
\end{abstract}
\maketitle

\section{Introduction}
In 4f--3d magnets rich in Fe or Co, the 3d electrons usually provide most of the magnetization $M$, and exchange between the 3d moments largely determines the Curie temperature $T_C$. The 4f shell often makes the largest contribution to the magnetocrystalline anisotropy~\cite{buschow77,herbst91,franse93}. This contribution depends on the many-electron state of the localized shell, on the crystal field (CF) acting on its aspherical charge and on the exchange field of the 3d sublattice acting on its spin. In this work we examine how accurately the two fields can be obtained from density-functional theory (DFT) with the 4f shell kept in the core, and which approximations control the resulting anisotropy and its temperature dependence.

This question arises in computational searches for new rare-earth magnets. To reduce the Sm and Dy content of permanent magnets~\cite{gutfleisch11,kovacs20}, we need to know how each substitution affects both phase stability and magnetic properties. A substitution that increases the magnetic moment of a rare-earth compound may also favor a different crystal structure or make the compound unstable against decomposition. A high-throughput search for stable magnets therefore requires a consistent treatment of the localized 4f electrons in calculations of both phase energies and magnetic properties.

At fixed composition, total-energy differences determine which crystal structure and magnetic arrangement are favored. Comparison with all competing phases gives the energy above the convex hull. Vacancy and antisite formation energies also depend on the chemical potentials of the constituent elements. Vacancies and antisites can change the moments and exchange interactions of nearby atoms.

Databases based on DFT contain crystal structures, formation energies and magnetic moments for large sets of compounds~\cite{jain13,curtarolo12,saal13}. These data have been used to screen magnets~\cite{korner16} and train machine-learning (ML) models to predict $T_C$~\cite{nelson19}. The reliability of these predictions depends on the magnetic configurations sampled and the treatment of chemical disorder and temperature~\cite{antropov26}.

For rare-earth compounds, most databases still lack reliable estimates of stability against decomposition, energy above the convex hull, Curie temperature and magnetocrystalline anisotropy. With these data ML models could identify candidates for further calculations and synthesis. For each stable magnetic phase we need $M$, $T_C$ and the magnetocrystalline anisotropy. The rare-earth contribution to $M$ depends on the relative orientation of the 4f spin and orbital moments and on their alignment with the 3d sublattice.

We developed magnetic 4f-core pseudopotentials for Quantum ESPRESSO (QE) and modified the code to include the 4f spin density in the exchange--correlation (XC) potential~\cite{companion}. Excluding the narrow 4f bands from the valence calculation keeps the cost of structural relaxation comparable to that for a transition-metal compound.

In this approximation the 4f occupation and the spin moment of the 4f shell are fixed inputs. The shell remains in its Hund's-rule term. Its spin moment along the magnetization is $2S\,\mu_B$ for a pure spin and is smaller in the spin--orbit coupled ground state of a light rare earth. Either value can be placed in the core, and the exchange field is nearly the same (Sec.~\ref{sec:bex}). The 4f electrons do not participate directly in chemical bonding. Their spin polarizes the $s$, $p$ and $d$ electrons on the same atom and couples to the 3d moments mainly through the 5d states~\cite{buschow77,brooks91}. The localized 4f spin and the induced valence polarization both contribute to the spin magnetization. In the light rare earths the opposing orbital moment can substantially reduce the net ionic moment.

The magnetic-core approximation reproduces the main trends in equilibrium volume and bulk modulus across the lanthanide series~\cite{delin98,locht16} and describes the ground-state spin polarization of rare-earth magnets~\cite{locht16,hummler96a}. In RCo$_5$ the calculated Co spin moments range from 1.51 to 1.58~$\mu_B$ per Co atom~\cite{companion}. That study used the same bands to calculate the intersite exchange interactions $J_{ij}$ by spin-polarized RKKY and the inverse-susceptibility method~\cite{antropov03}. For SmCo$_5$, nonlocal rotations of the exchange field give $T_C=1041$~K in the random-phase approximation for the Co sublattice, close to the experimental value of 1020~K quoted in Ref.~\cite{companion}.

In RCo$_5$, replacing Sm by Nd leaves the Co spin moments nearly unchanged, yet the low-temperature easy direction changes from the $c$ axis to the basal plane~\cite{franse93,companion}. The Co exchange field acts on the 4f spin. When the Co magnetization rotates, spin--orbit coupling reorients the aspherical 4f charge relative to the CF. As the Co exchange field weakens and excited 4f states become populated, the easy direction can change~\cite{callen66,jensen91,kuzmin07}.

Traditional crystal-field theory (CFT) of rare-earth magnetism rests on three assumptions about the localized 4f shell. Each ion has an integer number $n$ of 4f electrons, their angular momenta obey Russell--Saunders (LS) coupling, and Hund's rules select the atomic ground state. The ``standard model'' of rare-earth magnetism~\cite{locht16} expresses these same assumptions in the language of DFT.

Spin--orbit coupling splits the ground term of total spin $S$ and orbital angular momentum $L$ into multiplets with $\mathbf J=\mathbf L+\mathbf S$. Each free-ion multiplet contains $2J+1$ degenerate states. The crystal field partially lifts the degeneracy of the ground multiplet~\cite{bethe29,vanvleck32,penney32} and can admix excited multiplets. Within a $J$ multiplet, the Stevens factors $\alpha_J$, $\beta_J$ and $\gamma_J$ determine the charge multipoles of the state $|4f^n;LSJM_J\rangle$~\cite{stevens52,elliott53,hutchings64,wybourne65,abragam70}. The filled 5s and 5p shells shield the 4f electrons from their surroundings. Early CFT calculations took the 4f radial moments $\rl{l}$ from atomic Hartree--Fock wave functions~\cite{freeman62}.

Since the earliest single-ion calculations of rare-earth anisotropy, the wave functions in traditional CFT have been linear combinations of these atomic states. Greedan and Rao restricted the calculation to the ground $J$ multiplet~\cite{greedan73}. De Wijn \emph{et al.}\ derived the CF matrix elements between different Sm$^{3+}$ multiplets in a study of SmAl$_2$ and SmSn$_3$~\cite{dewijn73}. Calculations for SmCo$_5$ included the mixing of excited multiplets~\cite{buschow74,sankar75,szpunar81}. Radwa\'nski used Hund's-rule states and atomic radial moments throughout the RCo$_5$ series~\cite{franse93,radwanski86}. The CF parameters and the exchange field acting on each ion were generally inferred from experiment.

A spherical 4f core has the same charge distribution for every direction of the moment and gives no 4f single-ion anisotropy. In earlier work we recovered this contribution by combining atomic Dirac--Fock wave functions with the nonspherical potential from a spin-polarized DFT calculation~\cite{zhang26}. In that study we specified the exchange field for each ion and used the same Co anisotropy throughout the series.

The atomic wave function alone cannot determine the CF parameters $A_l^m\rl{l}$. A point-charge model can give the wrong sign because orbital overlap and covalent bonding with neighboring atoms modify the electrostatic field~\cite{jorgensen63,newman71}. In metals the conduction electrons screen the ionic charges, and much of the CF comes from the valence electrons of the rare earth itself~\cite{richter98}.

In the late 1980s and the 1990s several groups combined band calculations with CFT. Zhong and Ching calculated the CF at the Nd sites in Nd$_2$Fe$_{14}$B from the electronic charge density~\cite{zhong89}. In SmCo$_5$, Richter \emph{et al.}\ obtained the correct signs of the CF parameters but overestimated the magnitude of $A_2^0$~\cite{richter92}. Hummler and F\"ahnle showed that $A_2^0$ in RCo$_5$ depends strongly on the treatment of the rare-earth 5p states~\cite{hummler96a}. They also applied the method to Nd$_2$Fe$_{14}$B~\cite{hummler96}. The CF parameters can be extracted from a local Hamiltonian in a Wannier basis~\cite{novak13} or by projecting the nonspherical potential onto atomic 4f orbitals~\cite{richter98,patrick19}.

When the 4f electrons are treated as valence states in the local spin-density approximation (LSDA), their occupations can be fractional, and Hund's second and third rules are not enforced. The orbital moment and anisotropy can then be incorrect. In CeSb early LDA+$U$ calculations of anisotropy and magneto-optics~\cite{liechtenstein94} used the on-site Coulomb interaction~\cite{anisimov91} to recover the Hund's-rule state with one occupied 4f band of predominantly spin-up, $m=-3$ character. Both the anisotropy and the magneto-optical spectra agreed better with experiment than in LSDA. A constraint on the spin and orbital moments that holds the 4f shell in its Hund's-rule state in LDA+$U$ calculations was introduced in Ref.~\cite{zhang25} and applied to the anisotropy of the RCo$_5$ series, together with open-core calculations with a constrained 4f density. In the present work the shell is held in this state by a different constraint, a potential on the 4f orbitals of the Hund's-rule determinant. The corresponding term of the energy functional vanishes in the required state (Sec.~\ref{sec:conmethod}).

For less than half filling the ground state with $J=L-S$ is not a single Slater determinant. The determinant with the maximal projections of $\mathbf L$ and $\mathbf S$, which a DFT+$U$ calculation can represent, has larger charge multipoles than the state $|J,J\rangle$, and Ke \emph{et al.}\ scale the anisotropy from DFT+$U$ by the ratio of the two~\cite{ke25}. In the single-ion model used here the multipoles follow from the many-electron eigenstates. These include the mixing of $J$ multiplets by the exchange and crystal fields, which changes the quadrupole moment of Sm in SmCo$_5$ substantially (Sec.~\ref{sec:det}).

Fixing the core occupation excludes real transitions to $4f^{n-1}$ and $4f^{n+1}$. In DFT+Hubbard-I the atomic solver treats the full $4f^n$ configuration, and the band calculation describes its coupling to the valence electrons~\cite{locht16,lichtenstein98,delange17,pourovskii20}. For a weak CF the ionic state remains close to the Hund's-rule state, but the CF parameters can depend strongly on the choice of 4f orbitals. In NdCo$_5$, widening the energy window for the Wannier orbitals from $[-2,2]$ to $[-10,10]$~eV reduces $A_6^6\rl{6}$ from 1134 to 45~K (Table~III of Ref.~\cite{pourovskii20}).

The 4f shell can be excited without changing its occupation. Each level in Figs.~\ref{fig:smlevels} and~\ref{fig:ndlevels} represents a state of the entire shell, with five 4f electrons in Sm$^{3+}$ and three in Nd$^{3+}$. The crystal and exchange fields split the free-ion multiplets and mix states of different $J$.

Radwa\'nski and Franse~\cite{radwanski96} plotted the Nd$^{3+}$ levels in Nd$_2$Fe$_{14}$B against the direction of the Fe molecular field (their Fig.~8). For RCo$_5$, earlier calculations show the Sm levels with and without exchange (Fig.~8 of Ref.~\cite{zhang26}) and the angular dependence of the Nd and Tb ground-state energies (Fig.~5 of Ref.~\cite{pourovskii20}).

Here we follow both ground and excited levels as the Co exchange field rotates from $c$ to $a$ at fixed lattice orientation. The level spacings can be tested by inelastic neutron scattering on SmCo$_5$~\cite{tils99} and NdCo$_5$~\cite{passos23}. The states have different magnetic moments, and their energies shift by different amounts as the field rotates. Changing their populations therefore changes both the magnetization and the anisotropy.

For each selected structure, we obtain the CF at 0~K from the first-order interaction of the aspherical 4f charge with the self-consistent potential. A second calculation with the 4f spin reversed at fixed Co magnetization gives the exchange field. At finite temperature we hold the CF fixed and scale the exchange field with the Co magnetization. We then examine two corrections. The first replaces the semilocal exchange between the 4f shell and the valence electrons by screened exchange. The second is the hybridization of the 4f states, which changes the CF and the exchange field. We test the pseudopotential CF against all-electron calculations and against total energies with the 4f electrons in the valence.

For the RCo$_5$ series we use the experimental lattice parameters. At low temperature the observed easy direction is along the $c$ axis for Sm, Gd, Er and Tm, in the basal plane for Nd, Tb and Dy, and on a cone for Pr and Ho~\cite{franse93}. We examine how the CF, the exchange field and the valence anisotropy determine the easy direction and its temperature dependence. The comparison includes the CF obtained by replacing the rare earth with yttrium~\cite{patrick19} and the reorientation temperatures calculated for the light rare earths~\cite{patrick19b}.

\section{Theory}\label{sec:cft}
Photoemission and inverse photoemission measurements on rare-earth metals place most 4f addition and removal peaks several eV from the Fermi level~\cite{lang81}. We therefore take the 4f occupation $n$ to be an integer and allow only virtual charge fluctuations. The intra-atomic Coulomb interaction (several eV) exceeds the spin--orbit coupling (0.1--0.3~eV per electron), which in turn exceeds the CF (10--50~meV). This separation of energies justifies LS coupling~\cite{russell25} and the use of Hund's rules to select the ground term and multiplet~\cite{hund25}.

For Co magnetization along the unit vector $\hat{\mathbf n}$, the single-ion Hamiltonian is
\begin{equation}
H=\lambda\,\mathbf L\cdot\mathbf S+\sum_{l=2,4,6}\theta_l\sum_m A_l^m\rl{l}\,O_l^m-2\mu_B B_{\rm ex}\,\hat{\mathbf n}\cdot\mathbf S ,
\label{eq:H}
\end{equation}
where $\lambda$ is the spin--orbit constant and $\mathbf L$ and $\mathbf S$ are the total orbital and spin angular momenta of the 4f shell. The Stevens operators $O_l^m$ act on $\mathbf L$, with factors $\theta_l$ for the LS term. The rare-earth site symmetry $6/mmm$ allows four CF parameters, $A_2^0$, $A_4^0$, $A_6^0$ and $A_6^6$. We assume a single mean field $B_{\rm ex}$ that follows the Co magnetization. In Eq.~(\ref{eq:H}), positive $B_{\rm ex}$ favors a 4f spin antiparallel to the Co spins.
The curves in Figs.~\ref{fig:smlevels} and~\ref{fig:ndlevels} show the many-electron energies $E_i(\vartheta)$ of Eq.~(\ref{eq:H}) as a function of the field angle $\vartheta$ from $c$ in the $ac$ plane. They are energies of the whole 4f shell, in contrast to a Kohn--Sham band energy $\epsilon_{\nu\mathbf k}$, which belongs to a one-electron state at wave vector $\mathbf k$. Each figure shows the lowest 36 levels. The thermal sum includes all 66 states of the six $^6H$ multiplets of Sm or all 52 states of the four $^4I$ multiplets of Nd.

To isolate the effect of $J$ mixing, we repeat the calculation within the ground multiplet. A separate calculation retains only the rank-2 CF. In the rank-2 limit the 4f contribution to the first anisotropy constant is $K_1^{4f}\propto-\alpha_J J(J-\tfrac12)A_2^0\rl{2}$.

The first-order CF uses the valence density of the spherical-core calculation. Hybridization with the valence bands allows virtual 4f$^n\to$4f$^{n\pm1}$ fluctuations. They add a covalent term to the CF and change the exchange field. We also examine how a Hubbard $U$ on Co changes the valence charge and hence the CF. We neglect two-ion 4f--4f interactions, magnetoelastic contributions and any temperature dependence of the CF itself.

\section{Method}\label{sec:method}

\subsection{Magnetic 4f core}\label{sec:core}
We use QE~\cite{qe09,qe17}, the PBE functional~\cite{pbe96} and ultrasoft pseudopotentials~\cite{vanderbilt90}. In the rare-earth pseudopotential, the $n$ localized 4f electrons contribute to both the spherical core charge density $n_c$ and the core spin density $m_c$,
\begin{equation}
n_c(\mathbf r)=n_{pc}(r)+n\,\frac{u^2(r)}{4\pi r^2},\qquad
m_c(\mathbf r)=2S\,\frac{u^2(r)}{4\pi r^2},
\label{eq:core}
\end{equation}
where $u(r)$ is the radial 4f function, $n_{pc}$ is the partial core density from the remaining core states, and $S$ is the Hund's-rule spin. This $m_c$ describes a shell with a pure spin. In the spin--orbit coupled state $|J,J\rangle$ of a light rare earth the spin projection along the moment is smaller than $S$, and $m_c$ can be reduced accordingly. We use the full spin unless stated otherwise. The core spin polarizes the valence electrons through the XC potential $v^\sigma_{\rm xc}[n_v+n_c,\,m_v+m_c]$, where $n_v$ and $m_v$ are the valence charge and spin densities.

The f waves of the valence electrons at the rare-earth site are the tails of orbitals of the neighboring atoms. They contribute to the aspherical valence charge near the 4f shell. A potential with projectors only for $s$, $p$ and $d$ waves describes their scattering incorrectly, so we include f projectors at two energies above the 4f level, 0.6 and 2.5~Ry. They reproduce the all-electron f scattering so closely that the 4f resonance reappears among the valence states. We remove it by a repulsive term on the 4f orbital in the nonlocal part of the pseudopotential. The f phase shift of an atom with the 4f shell in the core is then reproduced within $0.05\pi$ up to 3~Ry.

\subsection{Crystal-field parameters}\label{sec:cfmethod}
The spherical core density in Eq.~(\ref{eq:core}) does not depend on the direction of the moment, so the 4f single-ion anisotropy comes from the aspherical part of the atomic 4f charge. For a moment along $\hat{\mathbf e}$ this part is
\begin{equation}
\Delta\rho(\mathbf r)=\frac{u^2(r)}{4\pi r^2}\sum_{l=2,4,6}q_l\,P_l(\hat{\mathbf r}\cdot\hat{\mathbf e}),
\label{eq:drho}
\end{equation}
where $P_l$ is a Legendre polynomial and the 4f state fixes the multipoles $q_l$. In Eq.~(\ref{eq:drho}) $u(r)$ is the scalar-relativistic 4f function of the free R$^{3+}$ ion, calculated with spin polarization in PBE, for the spin channel that carries the aspherical charge. The function of the neutral atom is more extended and gives a weaker $A_2^0\rl{2}$. At fixed valence density, the first-order interaction energy of $\Delta\rho$ with the crystal potential is
\begin{align}
E^{(1)}(\hat{\mathbf e})&=\int\Delta\rho(\mathbf r)\,\big[V^{\rm H}(\mathbf r)+v^{\sigma}_{\rm xc}(\mathbf r)\big]\,d^3r \nonumber\\
&=\sum_{l}\frac{q_l}{2l+1}\sum_m Y_{lm}(\hat{\mathbf e})\,W_{lm},
\label{eq:e1}
\end{align}
where $Y_{lm}$ are real spherical harmonics. Each component of the potential enters through its average over the 4f radial density,
\begin{align}
W_{lm}&=\int_0^\infty u^2(r)\,\big[V^{\rm H}_{lm}(r)+V^{\rm xc}_{lm}(r)\big]\,dr, \nonumber\\
V_{lm}(r)&=\int d\Omega\,Y_{lm}(\hat{\mathbf r})\,V(\mathbf r).
\label{eq:wlm}
\end{align}
The electrostatic potential $V^{\rm H}$ includes the local ionic pseudopotentials and the Hartree potential of the valence electrons. The spin channel $\sigma$ in $v^\sigma_{\rm xc}$ is the majority channel for $n\le7$ and the minority channel for $n>7$. Above half filling the majority shell is spherical, so only the minority electrons contribute to the aspherical charge. In Stevens' normalization the CF parameters are
\begin{gather}
A_l^m\rl{l}=a_{lm}\,W_{lm}, \nonumber\\
a_{20}=\tfrac14\sqrt{5/\pi},\; a_{40}=\tfrac{3}{16\sqrt\pi}, \nonumber\\
a_{60}=\tfrac{1}{32}\sqrt{13/\pi},\; a_{66}=\tfrac{1}{64}\sqrt{6006/\pi}.
\label{eq:first}
\end{gather}
We evaluate the electrostatic term in reciprocal space using the 4f form factor $F_l(G)$,
\begin{align}
W^{\rm H}_{lm}&=4\pi\sum_{\mathbf G}V^{\rm H}(\mathbf G)\,e^{i\mathbf G\cdot\mathbf R}\,i^l\,F_l(G)\,Y_{lm}(\hat{\mathbf G}), \nonumber\\
F_l(G)&=\int_0^\infty u^2(r)\,j_l(Gr)\,dr,
\label{eq:wh}
\end{align}
where $\mathbf R$ is the rare-earth position, $\mathbf G$ is a reciprocal lattice vector and $j_l$ is a spherical Bessel function. To obtain the XC contribution, we vary the charge and spin densities together. Only the selected spin channel changes, so the derivative yields
\begin{multline}
\int\Delta\rho\,v^\sigma_{\rm xc}\,d^3r=\frac{d}{d\lambda}\,E_{\rm xc}\big[n_v+n_c+\lambda\Delta\rho,\\
m_v+m_c+s\lambda\Delta\rho\big]\Big|_{\lambda=0},
\label{eq:xc}
\end{multline}
where $s=+1$ for $n\le7$ and $s=-1$ for $n>7$. In Eq.~(\ref{eq:xc}), $\lambda$ scales the added charge multipole. It is not the spin--orbit constant of Eq.~(\ref{eq:H}). For each unit multipole $u^2P_l/(4\pi r^2)$ we obtain the derivative from the first derivatives of the functional with respect to the spin densities and their gradients. We reconstruct the valence density on an atom-centered grid~\cite{becke88} by summing its plane-wave components and evaluate the XC energy with \texttt{libxc}~\cite{lehtola18} through PySCF~\cite{sun20}. The orientations $\hat{\mathbf e}=\hat{\mathbf z}$ and $\hat{\mathbf e}=\hat{\mathbf x}$ give $W^{\rm xc}_{l0}$ and $W^{\rm xc}_{66}$, respectively.

In the ultrasoft scheme the valence density is the sum of a plane-wave part and augmentation charges, which are pseudized inside 1.2--1.8~bohr of the nucleus~\cite{vanderbilt90}. Because the maximum of the 4f radial density lies inside this region, we restore the valence density there from the all-electron and pseudo partial waves $\phi_i$ and $\tilde\phi_i$ of the projector channels~\cite{blochl94},
\begin{equation}
\delta n(\mathbf r)=\sum_{ij}\rho_{ij}\left[\phi_i(\mathbf r)\phi_j(\mathbf r)-\tilde\phi_i(\mathbf r)\tilde\phi_j(\mathbf r)-Q_{ij}(\mathbf r)\right],
\label{eq:onec}
\end{equation}
where $\rho_{ij}$ are the occupations of the channels and $Q_{ij}$ are the pseudized augmentation functions. The pseudization conserves the multipole moments of each pair, so the Hartree potential of $\delta n$ vanishes outside the augmentation region. We add it to $V^{\rm H}_{lm}$ in Eq.~(\ref{eq:wlm}).

The PBE functional describes the exchange between the 4f shell and the valence electrons only approximately, and we also evaluate this exchange directly,
\begin{multline}
E_{\rm x}[\rho^{4f}]=-\sum_{mm'}\rho^{4f}_{mm'}\sum_jf_j\iint\phi_m^*(\mathbf r)\,\psi_j(\mathbf r)\,W(\mathbf r,\mathbf r')\\
\times\psi_j^*(\mathbf r')\,\phi_{m'}(\mathbf r')\,d^3r\,d^3r' ,
\label{eq:exx}
\end{multline}
where $\phi_m$ are the 4f orbitals, $\rho^{4f}_{mm'}$ is the occupation matrix of the aspherical part of the 4f shell, and $\psi_j$ are the valence states of the same spin with occupations $f_j$. The interaction $W$ is the Coulomb interaction screened by the valence electrons in the rare-earth sphere, in the static random-phase approximation. We evaluate Eq.~(\ref{eq:exx}) with an all-electron full-potential linearized augmented-plane-wave (LAPW) method with the 4f spin in the core, inside the rare-earth sphere of radius 2.8~bohr. There the CF terms of Eq.~(\ref{eq:exx}) replace the PBE exchange--correlation terms. The electrostatic term and the XC term outside the sphere are those of the pseudopotential calculation. Before Eq.~(\ref{eq:exx}) is evaluated, the f components of the LAPW valence states are made orthogonal to the 4f function, as they are in the pseudopotential calculation. No correlation term is added to the screened exchange. In PBE the correlation part of $A_2^0\rl{2}$ inside the sphere is $-8$~K for Pr to Gd and $+2$ to $+6$~K for Tb to Tm. For this step the 4f function is calculated in the crystal potential with exact exchange within the 4f shell, which removes its self-interaction.

Equations~(\ref{eq:xc}) and~(\ref{eq:exx}) refer to the spin channel that carries the aspherical charge when the 4f spin is saturated. In a state with a smaller spin projection a part of this charge is in the other channel. Section~\ref{sec:inside} gives the CF for both channels and its effect.

\subsection{Exchange field}\label{sec:bexmethod}
At fixed Co magnetization, the energy required to reverse the 4f spin in Eq.~(\ref{eq:H}) is $4\mu_BB_{\rm ex}S$. We calculate the total energies with the 4f spin antiparallel ($E_\downarrow$) and parallel ($E_\uparrow$) to the Co spins. The corresponding exchange field is
\begin{equation}
B_{\rm ex}=\frac{E_\uparrow-E_\downarrow}{4\mu_BS}.
\label{eq:bex}
\end{equation}
We calculate it with QE in PBE and with the LAPW method in PBE and in the local spin-density approximation (LSDA)~\cite{pw92}. In these calculations the 4f core carries the Hund's-rule spin moment $2S\,\mu_B$. A rotation of the 4f spin by $20^\circ$ gives the same field as its reversal within 1--2\% for SmCo$_5$ and TbCo$_5$. The dependence of the field on the spin of the core is examined in Sec.~\ref{sec:bex}.

With the 4f shell in the core, hybridization of the 4f states does not contribute to $B_{\rm ex}$. For Gd and the heavy rare earths the Hund's-rule state with the moment along the quantization axis is a single determinant. We represent it in LSDA+$U$ with the 4f electrons in the valence and spin--orbit coupling included. The calculation starts with the constraining potential of Sec.~\ref{sec:conmethod}, which holds the shell in this determinant, and continues without it to self-consistency. $U$ acts on the 4f shell with $J=0$ and the fully localized double counting. For Tb, Dy and Ho it is chosen such that the gap between the highest occupied and the lowest empty 4f level is close to the sum $\Delta_-+\Delta_+$ of the thresholds measured in the elemental metals~\cite{lang81}. This gives $U=6.4$, 7.4 and 7.0~eV. We use 7.0~eV for Gd and 7.05~eV for Er. Appendix~\ref{app:details} lists the resulting gaps. The energies of the antiparallel and parallel arrangements then give $B_{\rm ex}$ including hybridization. For Tb we use rotations of the 4f spin by $20^\circ$ and $160^\circ$, because after the complete reversal the orbital moment of the 4f shell is reduced to 2.78~$\mu_B$.

\subsection{Single-ion model and anisotropy constants}
We diagonalize the Hamiltonian in Eq.~(\ref{eq:H}) using all $(2L+1)(2S+1)$ states of the Hund's-rule LS term. For the series calculations, the free-ion parameter $\zeta_{4f}$ is the spin--orbit constant deduced from the optical spectra of lanthanide ions in LaF$_3$~\cite{carnall89}. We set $\lambda=\pm\zeta_{4f}/2S$ (upper sign for $n<7$). For the detailed Sm and Nd spectra we specify $\lambda$ through the free-ion multiplet separations in Secs.~\ref{sec:smspec} and~\ref{sec:ndlevels}.

The axial rank-2 and in-plane rank-6 terms involve $O_2^0=3L_z^2-L(L+1)$ and $O_6^6=\tfrac12(L_+^6+L_-^6)$. The occupied 4f orbitals determine the factors $\theta_l$,
\begin{widetext}
\begin{equation}
\theta_l=\frac{c_l\sum_{m\in{\rm occ}}(2\ell+1)(-1)^m\begin{pmatrix}\ell&l&\ell\\0&0&0\end{pmatrix}\begin{pmatrix}\ell&l&\ell\\-m&0&m\end{pmatrix}}{\langle L,L|O_l^0|L,L\rangle},\qquad \ell=3,\quad c_2=2,\;c_4=8,\;c_6=16,
\label{eq:theta}
\end{equation}
\end{widetext}
where the sum runs over the occupied orbitals of the Hund's-rule determinant with $M_L=L$. It includes all $n$ electrons for $n\le7$ and only the $n-7$ minority electrons above half filling. Projecting Eq.~(\ref{eq:theta}) onto the ground multiplet gives the Stevens factors $\alpha_J$, $\beta_J$, $\gamma_J$ for the allowed ranks. In Gd$^{3+}$ the half-filled 4f shell has $L=0$ and the single-ion CF term vanishes.

For the Co magnetization at polar angle $\vartheta$ to $c$ and azimuth $\varphi$ in the basal plane, the free energy per formula unit is
\begin{equation}
F(\vartheta,\varphi,T)=-k_BT\ln{\rm Tr}\,e^{-H(\vartheta,\varphi)/k_BT}+K_{\rm val}(T)\sin^2\vartheta,
\label{eq:F}
\end{equation}
where $K_{\rm val}$ is the anisotropy of the Co 3d and rare-earth 5d electrons. We scale the exchange field with the reduced Co magnetization $m(T)$. In LSDA calculations for TbCo$_5$ with the Co moments tilted by $40^\circ$ and $66^\circ$ from $c$ the field varies as $m^{1.2}$, where $m$ is the reduced component of the Co magnetization along $c$, and we use this power. For the valence anisotropy we assume the cubic scaling of the second-rank single-ion term~\cite{callen66}. For $m(T)$ we use the expression of Ref.~\cite{kuzmin05},
\begin{gather}
B_{\rm ex}(T)=B_{\rm ex}\,m^{1.2}(T),\quad K_{\rm val}(T)=K_{\rm val}\,m^3(T), \nonumber\\
m(T)=\big[1-s\,t^{3/2}-(1-s)\,t^{p}\big]^{1/3},
\label{eq:mT}
\end{gather}
with $t=T/T_C$, $s=0.7$ and $p=5/2$. We minimize $F$ over $\vartheta$ at each of the two azimuths $\varphi=0$ and $30^\circ$. The lower of the two minima gives the easy direction. We obtain the anisotropy constants from $F(\vartheta,0,T)-F(0,0,T)=K_1\sin^2\vartheta+K_2\sin^4\vartheta+K_3\sin^6\vartheta$.

For the valence anisotropy we use the generalized gradient approximation (GGA) with $U=1.9$~eV and $J=0.8$~eV on Co 3d. These parameters were tested for YCo$_5$ and LaCo$_5$ in Ref.~\cite{nguyen18}. The anisotropy is the change of the band energy when spin--orbit coupling is added to the self-consistent potential for moments along $a$ and $c$. We calculate it for every compound with the 4f spin antiparallel and parallel to the Co spins. The two values differ,
\begin{equation}
E(\hat{\mathbf x})-E(\hat{\mathbf z})=K_{\rm val}\mp2\mu_BB_{\rm ex}S\,\alpha ,
\label{eq:kval}
\end{equation}
with the upper sign for the antiparallel ground state. The second term is linear in the 4f spin. It describes a small anisotropy of the exchange field, $B_{\rm ex}(\vartheta)=B_{\rm ex}(1+\alpha\sin^2\vartheta)$, which we include in Eq.~(\ref{eq:H}). We obtain $\alpha$ as the difference of the two anisotropies divided by the difference $E_\uparrow-E_\downarrow$ of the total energies of the same two calculations. This ratio does not depend on the 4f spin moment used in them. The term linear in the 4f spin is thus taken proportional to the exchange field of the model, which is smaller than that of the PBE+$U$ calculation. For Pr, Nd and Sm the 4f core in these calculations carries the spin moment of the state $|J,J\rangle$, 1.6, 2.45 and 3.57~$\mu_B$, and for the heavy rare earths $2S\,\mu_B$. $K_{\rm val}$ is 4.6--4.9~meV per formula unit (f.u.) for all compounds and $\alpha$ is 0.3--0.9\% (Table~\ref{tab:field}). At zero temperature the sum of the two terms in Eq.~(\ref{eq:kval}) is 3.9--4.7~meV/f.u.

QE calculations give 4.08~meV/f.u.\ for NdCo$_5$ and 3.96~meV/f.u.\ for SmCo$_5$ in the ground state, compared with 4.01 and 3.81~meV/f.u.\ from the LAPW method with the same functional. Rotating the aspherical Nd 4f charge with the moment changes the valence anisotropy by 0.2\%, supporting the separation of 4f and valence contributions in Eq.~(\ref{eq:F}).

For Figs.~\ref{fig:theta} and~\ref{fig:k1} we digitized two sets of experimental data from Ref.~\cite{boust22}. The left panels of its Fig.~5.7 give the measured anisotropy constants~\cite{ermolenko76}, and Fig.~5.8(a) gives the magnetization angles compiled in Ref.~\cite{zhao91}.

\subsection{Valence relaxation and 4f--valence hybridization}
We add $\Delta\rho$ of Eq.~(\ref{eq:drho}) to the core charge and allow the valence electrons to respond self-consistently to its Hartree potential. We compare the resulting total-energy difference $E(\hat{\mathbf x})-E(\hat{\mathbf z})$ with $E^{(1)}(\hat{\mathbf x})-E^{(1)}(\hat{\mathbf z})$ from Eq.~(\ref{eq:e1}).

We estimate the covalent contribution to the CF in a separate DFT+$U$ calculation with the 4f electrons treated as valence states~\cite{dudarev98}. For 4f orbitals $c,c'$, we obtain the hybridization spectral density $\Gamma$ from the local Green function,
\begin{equation}
\Gamma(\varepsilon)=-\frac1\pi{\rm Im}\,\Delta(\varepsilon+i0),\qquad \Delta(z)=z-H_{\rm loc}-G_{\rm loc}(z)^{-1},
\label{eq:gamma}
\end{equation}
where $z$ is the complex energy and $H_{\rm loc}$ and $G_{\rm loc}$ are the local 4f Hamiltonian and Green function in a basis of Löwdin-orthogonalized 4f orbitals~\cite{timrov20}. Virtual transitions from the 4f shell to empty band states and from occupied band states to the 4f shell contribute to second order in the hybridization~\cite{schrieffer66}. For states $|F_0\rangle$ of the Hund's-rule term, the effective Hamiltonian is
\begin{widetext}
\begin{equation}
H_{\rm eff}=-\sum_{F}\sum_{cc'}\int d\varepsilon\,\frac{\Gamma_{c'c}(\varepsilon)[1-f(\varepsilon)]}{\varepsilon-\mu+\Delta_-+E_F^{(n-1)}}\;f^\dagger_{c'}|F\rangle\langle F|f_c
-\sum_{F'}\sum_{cc'}\int d\varepsilon\,\frac{\Gamma_{cc'}(\varepsilon)f(\varepsilon)}{\mu+\Delta_++E_{F'}^{(n+1)}-\varepsilon}\;f_{c'}|F'\rangle\langle F'|f^\dagger_c ,
\label{eq:heff}
\end{equation}
\end{widetext}
where $F$ and $F'$ run over the multiplet states of 4f$^{n-1}$ and 4f$^{n+1}$, respectively. The energies $E^{(n\pm1)}$ are relative to the lowest state of each configuration. The operators $f_c$ and $f^\dagger_c$ remove and add an electron in orbital $c$. Here $f$ is the Fermi function, $\mu$ is the Fermi energy and $\Delta_\pm$ are the electron addition ($+$) and removal ($-$) thresholds measured in the elemental metals~\cite{lang81}.

To extract the covalent corrections, we make a least-squares fit of $H_{\rm eff}$ to a constant plus the CF operators $\theta_lA_l^m\rl{l}O_l^m$ in the $2L+1$ orbital states of the Hund's-rule term. In the Brillouin--Wigner approximation~\cite{gunnarsson83}, we include the energy shift $\delta E$ in the denominators of Eq.~(\ref{eq:heff}) and solve for it self-consistently. Appendix~\ref{app:details} specifies the projections, broadening and interaction parameters.

\subsection{Constraining potential for the 4f determinant}\label{sec:conmethod}
With the 4f electrons in the valence, an LSDA+$U$ calculation has many self-consistent solutions that differ in the occupied f orbitals, and the solution reached depends on the starting occupations~\cite{dorado09}. The occupation matrix can be imposed during the first iterations and then released~\cite{dorado09,allen14}, and the spin and orbital moments of the shell can be constrained with a penalty functional~\cite{zhang25,ma15}. External potentials on selected atomic orbitals have been used to shift their energies~\cite{du14}. Here we introduce a constraint that acts directly on the orbitals of the required state and is a part of the energy functional.

Let $\hat n$ be the occupation matrix of the 4f shell in its 14 spin orbitals, $n$ the number of 4f electrons of the ion, and $\hat{\mathbf s}$ the direction of the 4f spin. In the Hund's-rule determinant the spin has the projection $S$ and the orbital angular momentum the projection $\mp L$ on $\hat{\mathbf s}$ (upper sign for $n<7$). Its orbitals are eigenstates of the spin projection on $\hat{\mathbf s}$ and of $\boldsymbol\ell\cdot\hat{\mathbf s}$ with eigenvalue $m$. For $n\le7$ they have majority spin and the $n$ lowest values $m=-3,-2,\dots$ For $n>7$ all majority orbitals are occupied together with the minority orbitals with the $n-7$ highest values of $m$. Let $\hat P$ be the projector on these $n$ spin orbitals. We add to the LSDA+$U$ energy the term
\begin{equation}
E_D=D\,{\rm Tr}\big[(\tfrac12-\hat P)(\hat n-\hat P)\big],
\label{eq:econ}
\end{equation}
with a constant $D>0$. The corresponding potential on the 4f orbitals,
\begin{equation}
\hat W=D\,(\tfrac12-\hat P),
\label{eq:w}
\end{equation}
does not depend on $\hat n$. It lowers the orbitals of the determinant by $D/2$ and raises the other 4f orbitals by $D/2$.

Because the eigenvalues of $\hat n$ lie between 0 and 1,
\begin{equation}
{\rm Tr}\big[(\tfrac12-\hat P)(\hat n-\hat P)\big]=\tfrac12\big[n-{\rm Tr}(\hat P\hat n)\big]+\tfrac12\,{\rm Tr}\big[(1-\hat P)\hat n\big]\ge0 .
\label{eq:dev}
\end{equation}
The first term is half the number of holes in the orbitals of the determinant, and the second is half the number of electrons in the other 4f orbitals. $E_D$ vanishes only for $\hat n=\hat P$. The same quantity can be written as
\begin{equation}
E_D=\frac D2\,{\rm Tr}\big[\hat n(1-\hat n)\big]+\frac D2\,{\rm Tr}\big[(\hat n-\hat P)^2\big].
\label{eq:split}
\end{equation}
The first term has the form of the rotationally invariant $+U$ energy~\cite{dudarev98}. It vanishes for every determinant and penalizes fractional occupations. The second term selects the required determinant. With $J=0$ and the fully localized double counting the potential of LSDA+$U$ is $U(\tfrac12-\hat n)$. For $\hat n$ close to $\hat P$ the potential $\hat W$ thus acts on the 4f levels as an increase of $U$ by $D$. A larger $U$ stabilizes all determinants equally, whereas $\hat W$ favors one of them.

The total energies reported below do not include $E_D$. They are the LSDA+$U$ energies of the constrained state. The derivative of the constrained functional with respect to $D$ is the deviation in Eq.~(\ref{eq:dev}), which we use to check the calculation (Sec.~\ref{sec:con}). The projector $\hat P$ is defined for any direction $\hat{\mathbf s}$ and rotates with the moment. Calculations for different directions of the moment therefore refer to the same state of the ion, as required for the anisotropy.

For comparison we use a constraint on the moments of the shell,
\begin{equation}
E_M=\frac{c_S}2\,(M_S-M_S^0)^2+\frac{c_L}2\,(M_L-M_L^0)^2 ,
\label{eq:emom}
\end{equation}
where $M_S={\rm Tr}(\boldsymbol\sigma\cdot\hat{\mathbf s}\,\hat n)$ and $M_L={\rm Tr}(\boldsymbol\ell\cdot\hat{\mathbf s}\,\hat n)$ are the projections of the spin moment and of the orbital angular momentum of the shell on $\hat{\mathbf s}$, and $M_S^0=2S$ and $M_L^0=\mp L$ are their values in the determinant. The potential of this term is $h_S\,\boldsymbol\sigma\cdot\hat{\mathbf s}+h_L\,\boldsymbol\ell\cdot\hat{\mathbf s}$ with the fields $h_S=c_S(M_S-M_S^0)$ and $h_L=c_L(M_L-M_L^0)$. The orbital field shifts the 4f orbital with projection $m$ by $h_Lm$ in both spin channels. Reference~\cite{zhang25} constrains the same two moments with the penalty functional of Ref.~\cite{ma15}. The energies reported with this constraint do not include $E_M$.

\section{\texorpdfstring{Test on the RCo$_5$ series}{Test on the RCo5 series}}\label{sec:results}
\subsection{First-order crystal field}\label{sec:first}
The electrostatic contribution to $A_2^0\rl{2}$ is negative throughout the series (Table~\ref{tab:cf}). The XC contribution is positive and decreases from 175~K in PrCo$_5$ to 94~K in TmCo$_5$. It cancels 49\% of the electrostatic term in PrCo$_5$ and 21--39\% in the other compounds.

Electrostatic repulsion is strongest where the 4f and valence densities overlap most. Exchange and correlation reduce the probability of finding two electrons close together, so the XC energy decreases most along the same directions. We associate this XC term with the overlap contribution in the superposition model~\cite{newman71}.

\begin{table}[tb]\centering\small\setlength{\tabcolsep}{1.5pt}
\caption{First-order CF parameters $A_l^m\rl{l}$ (K) in PBE for pseudopotentials with f projectors and the free-ion 4f function. The sums include the electrostatic (Hartree) and XC terms. The Hartree term contains the correction of Eq.~(\ref{eq:onec}). $B_{\rm ex}$ is the PBE exchange field from the energy of 4f spin reversal in QE. Components and totals are rounded independently.}
\label{tab:cf}
\begin{ruledtabular}\begin{tabular}{lrrrrrrrrr}
 & \multicolumn{3}{c}{$A_2^0\rl{2}$} & $A_4^0\rl{4}$ & $A_6^0\rl{6}$ & \multicolumn{3}{c}{$A_6^6\rl{6}$} & $B_{\rm ex}$\\
\cline{2-4}\cline{7-9}
R & Hartree & XC & sum & sum & sum & Hartree & XC & sum & (T)\\\hline
Pr & $-$357 & 175 & $-$182 & $-$34 & 12 & 261 & 68 & 330 & 504\\
Nd & $-$399 & 155 & $-$245 & $-$28 & 9 & 197 & 56 & 253 & 465\\
Sm & $-$425 & 131 & $-$294 & $-$21 & 7 & 135 & 41 & 176 & 400\\
Gd & $-$458 & 115 & $-$344 & $-$17 & 5 & 92 & 31 & 122 & 351\\
Tb & $-$461 & 124 & $-$337 & $-$28 & 9 & 152 & 82 & 234 & 319\\
Dy & $-$457 & 116 & $-$341 & $-$26 & 8 & 137 & 70 & 207 & 295\\
Ho & $-$467 & 109 & $-$358 & $-$24 & 7 & 112 & 58 & 170 & 267\\
Er & $-$452 & 101 & $-$351 & $-$23 & 7 & 111 & 51 & 162 & 248\\
Tm & $-$438 & 94 & $-$344 & $-$21 & 6 & 98 & 44 & 142 & 230
\end{tabular}\end{ruledtabular}
\end{table}

$A_2^0\rl{2}$ depends on both the f projectors and the 4f function. In SmCo$_5$ the total is $-294$~K. Without the f projectors it is less negative by 75~K, and the 4f function of the neutral atom makes it less negative by a further 67~K.

We tested the pseudopotential CF against all-electron LAPW calculations inside the rare-earth sphere of radius 2.8~bohr, with the same 4f function and functional. Three effects enter the comparison. The first is the Brillouin-zone sampling. On a $6\times6\times7$ mesh with a smearing of 0.02~Ry the electrostatic part of $A_2^0\rl{2}$ is smaller in magnitude by 26~K in SmCo$_5$ and by 27~K in TbCo$_5$ than on the $10\times10\times11$ mesh with 0.005~Ry used here (Appendix~\ref{app:details}). The second is the pseudized augmentation charge. The correction of Eq.~(\ref{eq:onec}) changes $A_2^0\rl{2}$ by $-8$ and $-6$~K for Pr and Nd, by $+2$ to $+26$~K for the other elements except Ho, and by $+47$~K for Ho, whose 5p radius is the smallest. The third concerns the LAPW calculation. Its valence states have f components that are not orthogonal to the 4f function of the core. The overlap of the corresponding radial functions is 0.09--0.24. This 4f character makes the electrostatic $A_2^0\rl{2}$ more negative by 15~K for Tm and up to 28~K for Pr. The pseudopotential excludes it, and we treat the hybridization of the 4f states separately (Sec.~\ref{sec:cov}). With the f components made orthogonal to the 4f function, the LAPW electrostatic term inside the sphere is $-415$, $-453$, $-501$ and $-491$~K for Pr, Sm, Tb and Ho. The pseudopotential values with Eq.~(\ref{eq:onec}) are $-424$, $-453$, $-501$ and $-491$~K. From Pr to Er the two calculations differ by 3~K on average and by at most 9~K. For Tm the difference is 21~K. In LAPW calculations on meshes from $6\times6\times6$ to $16\times16\times16$ points this term varies within 7~K for SmCo$_5$ and 10~K for TbCo$_5$. The contributions of the same region to $A_4^0\rl{4}$ and $A_6^6\rl{6}$ agree within 5 and 15~K, and the XC contributions to $A_2^0\rl{2}$ within 19~K.

This comparison concerns the region inside the sphere. In SmCo$_5$ the outer region contains less than 1\% of the 4f charge, but it contributes $+45$~K to the electrostatic term and $+41$~K to the XC term of $A_2^0\rl{2}$, because the nonspherical potential increases with the distance from the nucleus. The first-order $A_2^0\rl{2}$ is therefore sensitive to the tail of the 4f function.

Near the maximum of the 4f radial density, the plane-wave fast Fourier transform (FFT) grid has too few points to resolve the in-plane rank-6 term. In a test with potentials without f projectors it overestimated the XC contribution to $A_6^6\rl{6}$ by 60--164~K from Pr to Gd and gave the wrong sign from Tb to Tm. For rank 2 the FFT and atom-centered grids agreed within 12~K. The XC integral must also use the radial density of the spin channel that carries the aspherical charge. The more localized net 4f spin density of Tb would give a much smaller XC contribution.

With this CF and the PBE exchange field the anisotropy of the 4f shell is too strong (Fig.~\ref{fig:theta} and Table~\ref{tab:model}). SmCo$_5$ has $K_1=39.2$ and 27.4~MJ\,m$^{-3}$ at 4 and 300~K, compared with the measured 29.5 and 17.9~MJ\,m$^{-3}$. The moment of TbCo$_5$ does not reach the $c$ axis below $T_C$, and that of DyCo$_5$ reaches it at 715~K instead of 352~K. PrCo$_5$ and HoCo$_5$ have easy planes instead of cones, and NdCo$_5$ has a cone instead of an easy plane.

\subsection{Exchange field}\label{sec:bex}
The exchange field can be tested directly in GdCo$_5$, where the 4f shell has no first-order CF anisotropy. High-field magnetization measurements give $233\pm12$~T, and the value from neutron scattering is $236\pm8$~T~\cite{kuzmin04}. PBE gives 351~T with QE and 350~T with the LAPW method, a factor of 1.5 too large. In LSDA the field is 276~T (Table~\ref{tab:field}). A fixed-spin-moment calculation gave 258~T~\cite{kuzmin04}. In PBE the QE and LAPW fields agree within 5\% for Sm and Tb. The QE field is smaller by 10\% for Nd and 15\% for Pr and larger by 9\% for Dy and Ho. LSDA reduces the all-electron PBE field by 14\% for Ho and up to 26\% for Pr, and we use it in the following.

\begin{table*}[t]\centering\small
\caption{CF parameters (K) for the 4f function calculated in the crystal with exact exchange. PBE: pseudopotential result in first order. Screened: with screened exchange between the 4f shell and the valence electrons inside the rare-earth sphere. The screened parameters enter the single-ion model. Total energy: $A_2^0\rl{2}$ and $A_6^6\rl{6}$ that reproduce $E(a)-E(c)$ and $E(b)-E(a)$ of the LSDA+$U$ calculations with the 4f electrons in the valence when $A_4^0\rl{4}$ is kept (Sec.~\ref{sec:det}).}
\label{tab:scr}
\begin{ruledtabular}\begin{tabular}{lrrrrrrr}
 & \multicolumn{3}{c}{$A_2^0\rl{2}$} & $A_4^0\rl{4}$ & $A_6^0\rl{6}$ & \multicolumn{2}{c}{$A_6^6\rl{6}$}\\\cline{2-4}\cline{7-8}
R & PBE & screened & total energy & screened & screened & screened & total energy\\\hline
Pr & $-$123 & $-$77 & $-$186$^{a}$ & $-$35 & 13 & 391 & 1244$^{a}$\\
Nd & $-$207 & $-$156 & $-$256$^{a}$ & $-$28 & 9 & 270 & 861$^{a}$\\
Sm & $-$275 & $-$219 & $-$348$^{a}$ & $-$20 & 5 & 156 & 649$^{a}$\\
Gd & $-$334 & $-$270 & -- & $-$16 & 3 & 91 & --\\
Tb & $-$291 & $-$281 & $-$250 & $-$29 & 11 & 298 & 432\\
Dy & $-$308 & $-$293 & $-$284 & $-$27 & 10 & 249 & 267\\
Ho & $-$335 & $-$323 & $-$331 & $-$24 & 8 & 193 & 149\\
Er & $-$334 & $-$311 & $-$342 & $-$22 & 7 & 177 & 207\\
Tm & $-$332 & $-$306 & -- & $-$20 & 6 & 148 & --
\end{tabular}\end{ruledtabular}

{\footnotesize $^{a}$With the 4f shell held in the Hund's-rule determinant by the constraining potential (Sec.~\ref{sec:det}).}
\end{table*}

\begin{table}[tb]\centering\small
\caption{Exchange field $B_{\rm ex}$ (T) from the all-electron calculations: PBE and LSDA with the 4f shell in the core, and LSDA+$U$ with hybridized 4f states. Valence anisotropy $K_{\rm val}$ (meV/f.u.)\ and anisotropy $\alpha$ (\%) of the exchange field, Eq.~(\ref{eq:kval}). The single-ion model uses the LSDA field of the 4f core for Pr, Nd and Sm and the field with hybridized 4f states from Tb to Tm.}
\label{tab:field}
\begin{ruledtabular}\begin{tabular}{lrrrrr}
 & \multicolumn{3}{c}{$B_{\rm ex}$} & &\\\cline{2-4}
R & PBE & LSDA & hybridized & $K_{\rm val}$ & $\alpha$\\\hline
Pr & 591 & 436 & -- & 4.64 & 0.85\\
Nd & 516 & 389 & -- & 4.74 & 0.85\\
Sm & 416 & 321 & -- & 4.70 & 0.88\\
Gd & 350 & 276 & 248 & 4.72 & 0.67\\
Tb & 306 & 250 & 211 & 4.79 & 0.70\\
Dy & 272 & 228 & 190 & 4.74 & 0.73\\
Ho & 246 & 211 & 164 & 4.89 & 0.63\\
Er & -- & 193 & 153 & 4.67 & 0.57\\
Tm & -- & 180 & 119$^{a}$ & 4.70 & 0.32
\end{tabular}\end{ruledtabular}

{\footnotesize $^{a}$Extrapolated from the state with the constraining potential, 155~T, as $1/(\Delta_-+\Delta_+)$.}
\end{table}

Hybridization of the 4f states lowers the energy more when the 4f spin is parallel to the Co spins. From Tb to Er it reduces the field to 0.78--0.84 of the value for the 4f core. The reduction becomes smaller when the 4f gap increases. In GdCo$_5$ the gap is about 11~eV and the reduction is only 10\%. The resulting 248~T is 5--6\% above the measured values. For an infinite gap the field of the 4f core is recovered within 2\% for Tb, Dy and Ho, and an increase of $U$ by 1.4--1.7~eV increases the field of TbCo$_5$ and DyCo$_5$ by about 20~T. In TmCo$_5$ the empty 4f states lie only 1.1~eV above the Fermi level, and the calculation without the constraint does not keep an integer 4f occupation. The value for this compound is an extrapolation.

For less than half filling the Hund's-rule ground state of the ion is not a single determinant, and LSDA+$U$ without the constraint does not preserve it. With the constraint the field of PrCo$_5$ and NdCo$_5$ is 4\% smaller than with the 4f core. Extrapolation to the measured gap suggests a reduction by about 9\%. We use the field of the 4f core for the light rare earths and examine the effect of a smaller field in Table~\ref{tab:approx}.

The fields of Table~\ref{tab:field} were calculated with the full spin moment $2S\,\mu_B$ of the Hund's-rule term in the core. Table~\ref{tab:corespin} compares them with the fields for a core that carries the spin moment of the state $|J,J\rangle$ (Sec.~\ref{sec:core}), which is smaller by 20\%, 18\% and 29\% for Pr, Nd and Sm. The energy of reversal decreases in the same proportion, and $B_{\rm ex}$ changes by only 0.4\%, 0.6\% and 1.4\%. For the heavy rare earths the state $|J,J\rangle$ has the full spin $S$, and the two cores coincide.

The spin moment of the valence electrons in the rare-earth sphere consists of two parts. The first is induced by Co. It is $-0.20\,\mu_B$ in the three compounds and is the same for both cores. The second follows the 4f spin and amounts to 0.014, 0.017 and 0.019~$\mu_B$ per $\mu_B$ of 4f spin for Pr, Nd and Sm, again for both cores. When the 4f spin is reversed, the second part reverses with it, and the energy changes through the exchange of the 4f spin with the first part. This explains why $B_{\rm ex}$ does not depend on the spin of the shell, and it supports the use of one value of $B_{\rm ex}$ for all states of the shell in Eq.~(\ref{eq:H}). The total spin moment does depend on the core. In SmCo$_5$ it is 1.9~$\mu_B$ per formula unit with the full spin and 3.4~$\mu_B$ with the spin of $|J,J\rangle$.

\begin{table}[tb]\centering\small
\caption{Energy of reversal of the 4f spin, $\Delta E=E_\uparrow-E_\downarrow$ (meV/f.u.), and exchange field (T) in LSDA for two spin moments $m_{4f}$ ($\mu_B$) of the 4f core: the full spin $2S$ of the Hund's-rule term and the spin moment of its ground state $|J,J\rangle$. $m_v$ is the spin moment of the valence electrons in the rare-earth sphere and $M_s$ the total spin moment per formula unit ($\mu_B$), both for the 4f spin antiparallel to the Co spins. Positive moments are parallel to the Co spins.}
\label{tab:corespin}
\begin{ruledtabular}\begin{tabular}{llrrrrr}
R & core & $m_{4f}$ & $\Delta E$ & $B_{\rm ex}$ & $m_v$ & $M_s$\\\hline
Pr & full spin & 2.00 & 100.9 & 436 & $-0.22$ & 4.92\\
 & $|J,J\rangle$ & 1.60 & 80.4 & 434 & $-0.22$ & 5.32\\
Nd & full spin & 3.00 & 135.0 & 389 & $-0.25$ & 3.94\\
 & $|J,J\rangle$ & 2.45 & 109.8 & 386 & $-0.24$ & 4.49\\
Sm & full spin & 5.00 & 185.5 & 321 & $-0.29$ & 1.94\\
 & $|J,J\rangle$ & 3.57 & 130.6 & 316 & $-0.27$ & 3.38
\end{tabular}\end{ruledtabular}
\end{table}

The screened exchange of Eq.~(\ref{eq:exx}) is not used for the exchange field. Evaluated in first order with the same screened interaction, the field exceeds the first-order LSDA value by 9\% in PrCo$_5$, 22\% in SmCo$_5$ and 37--46\% in TbCo$_5$, DyCo$_5$ and HoCo$_5$, whereas LSDA already overestimates the measured field of GdCo$_5$. The static screening by the electrons of the rare-earth sphere is therefore too weak for the exchange splitting, and the CF and the exchange field are not treated at the same level. The reduction of $|A_2^0\rl{2}|$ by screened exchange in Table~\ref{tab:scr} should be regarded as an upper estimate.

In NdCo$_5$ the calculated 389~T is smaller than the estimate of $(470\pm30)$~T from the PyCrystalField fit to the neutron spectrum~\cite{passos23}. It is larger than the 292~T of the DFT+Hubbard-I calculation~\cite{pourovskii20}.

\subsection{Screened exchange and spin reorientation}\label{sec:screen}
The 4f function of the crystal with exact exchange is more compact than that of the free ion in PBE. With it the first-order $A_2^0\rl{2}$ is smaller in magnitude than in Table~\ref{tab:cf}, by 59~K for Pr, 38~K for Nd, 46~K for Tb and 10--33~K for the other elements (Table~\ref{tab:scr}). Screened exchange between the 4f shell and the valence electrons makes $A_2^0\rl{2}$ still less negative. The change relative to PBE for the same 4f function is 46--64~K from Pr to Gd and 10--26~K from Tb to Tm. Exchange acts between electrons of the same spin. In the light rare earths the aspherical 4f charge has the spin direction of the 5d moment of the atom and in the heavy ones the opposite direction, so the change is larger for the light rare earths. Without screening it would be 143--150~K for the light and 70--84~K for the heavy rare earths. The higher-rank parameters change little.

With these CF parameters and the LSDA field of the 4f core, SmCo$_5$ has $K_1=32.0$ and 20.2~MJ\,m$^{-3}$ at 4 and 300~K, 8\% and 13\% above experiment. PrCo$_5$ has an easy cone at $42^\circ$, and the moment reaches the $c$ axis at 140~K, compared with the measured $23^\circ$ and 115~K. NdCo$_5$ still has a cone instead of the easy plane. In TbCo$_5$, DyCo$_5$ and HoCo$_5$ the calculated reorientation temperatures of 615, 470 and 205~K are higher than the measured values.

\begin{figure*}[t]\centering
\includegraphics[width=0.95\textwidth]{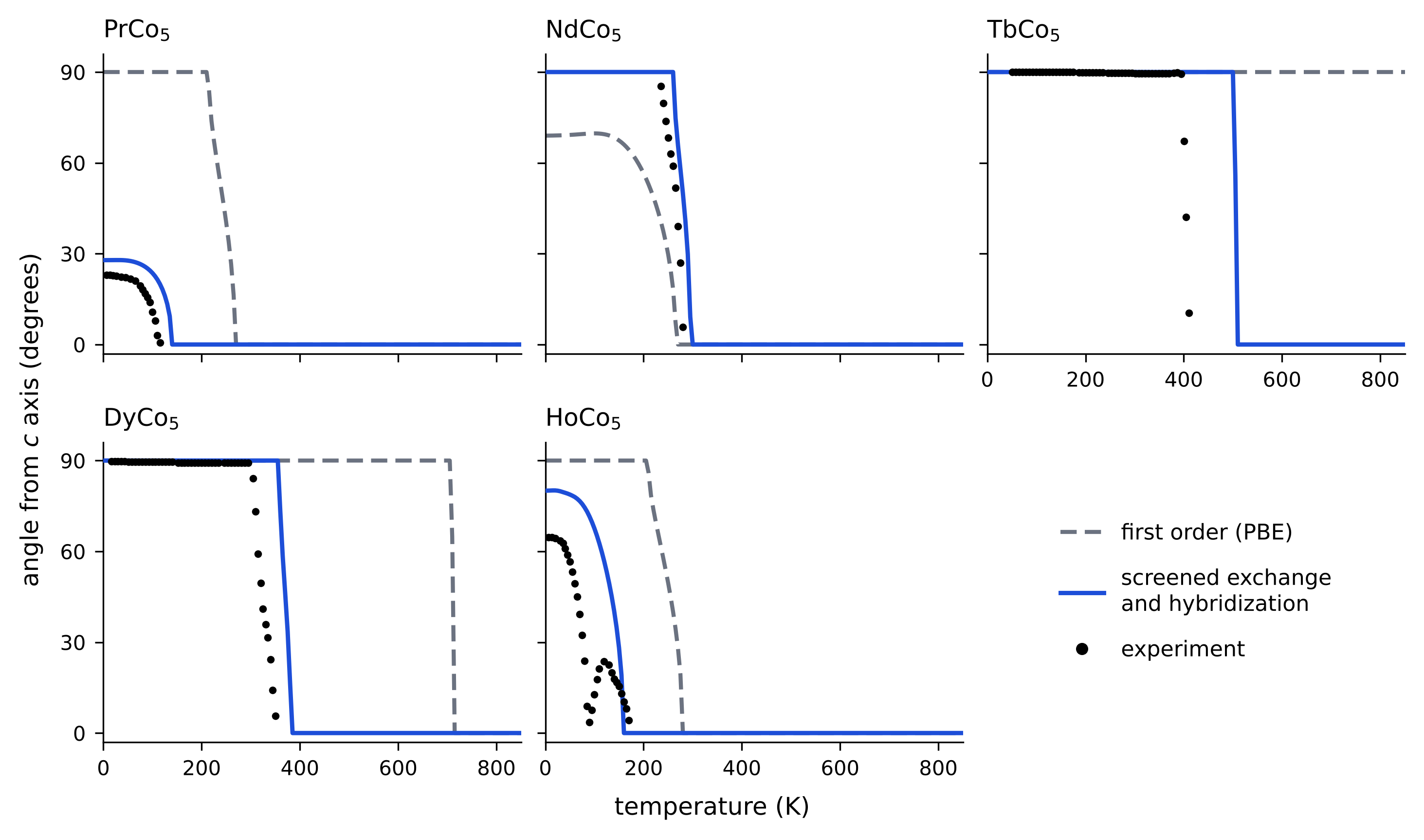}
\caption{Equilibrium magnetization angle from $c$ ($0^\circ$ for the axis, $90^\circ$ for the basal plane). Dashed curves: first-order CF and exchange field in PBE. Solid curves: screened 4f--valence exchange, LSDA exchange field and hybridization. Points: measured angles digitized from Fig.~5.8(a) of Ref.~\cite{boust22} using the compilation of Ref.~\cite{zhao91}. In SmCo$_5$, GdCo$_5$, ErCo$_5$ and TmCo$_5$ the calculated moment lies along $c$ at all temperatures, as observed.}
\label{fig:theta}
\end{figure*}

Hybridization removes most of these differences. In Pr, Nd and Sm it enters through the rank-6 terms of the CF (Sec.~\ref{sec:cov}), and from Tb to Tm through the exchange field. The model then gives the observed low-temperature easy axis, plane or cone in all compounds (Fig.~\ref{fig:theta} and Table~\ref{tab:model}). The cone angles are 28$^\circ$ in PrCo$_5$ and 80$^\circ$ in HoCo$_5$, compared with the measured 23$^\circ$ and 65$^\circ$. The moment reaches the $c$ axis at 140~K in PrCo$_5$, 295~K in NdCo$_5$, 510~K in TbCo$_5$, 380~K in DyCo$_5$ and 160~K in HoCo$_5$. The measured temperatures are 115, 282, 412, 352 and 172~K. The calculated temperatures are too high by 24\% for TbCo$_5$ and 22\% for PrCo$_5$ and lie within 8\% of experiment for the other three compounds. The digitized angles of HoCo$_5$ are not monotonic between 85 and 130~K, whereas the calculated angle decreases monotonically.

\begin{figure*}[t]\centering
\includegraphics[width=0.95\textwidth]{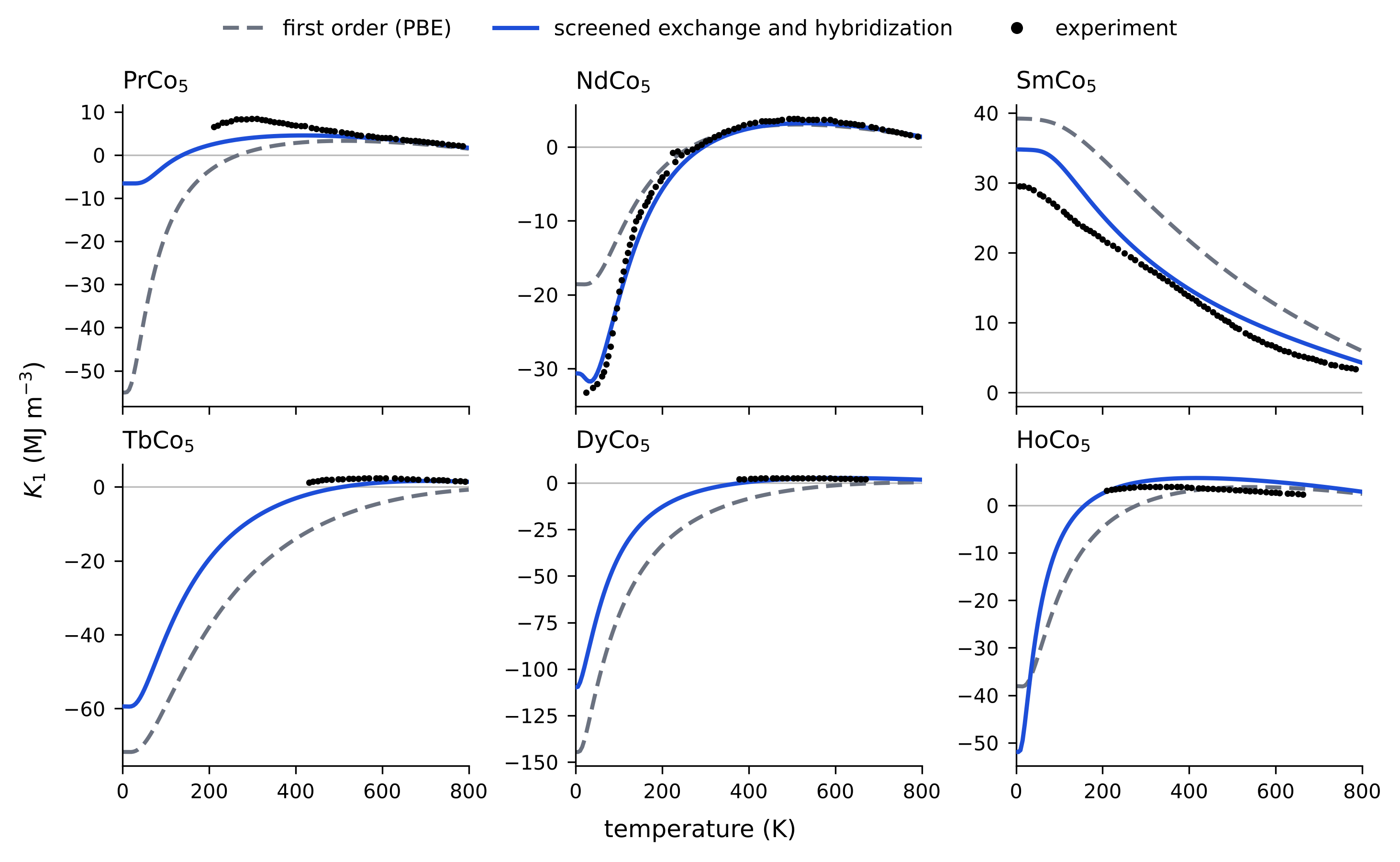}
\caption{First anisotropy constant $K_1(T)$ for six RCo$_5$ compounds. Dashed and solid curves: the two calculations of Fig.~\ref{fig:theta}. Points: measurements of Ref.~\cite{ermolenko76} digitized from Fig.~5.7 of Ref.~\cite{boust22}. We omitted the digitized NdCo$_5$ point at 15~K ($+14$~MJ\,m$^{-3}$) as a likely digitization error. Both neighboring points give $-33$~MJ\,m$^{-3}$.}
\label{fig:k1}
\end{figure*}

The calculated $K_1(T)$ of NdCo$_5$ follows the measured curve from 50~K upward (Fig.~\ref{fig:k1}). At 4~K it is $-31$~MJ\,m$^{-3}$, compared with the measured $-33$~MJ\,m$^{-3}$. In SmCo$_5$ the rank-6 terms increase $K_1$ at 4~K from 32.0 to 34.8~MJ\,m$^{-3}$ and decrease it at 300~K from 20.2 to 19.3~MJ\,m$^{-3}$.

\begin{table*}[t]\centering\small
\caption{Low-temperature easy directions and reorientation temperatures (K, rounded to 5~K). Hartree and PBE: first-order CF of Table~\ref{tab:cf} without and with the XC term and the PBE exchange field of that table. Screened: CF of Table~\ref{tab:scr} and the LSDA field of the 4f core. Hybridized: with the rank-6 covalent terms for Pr, Nd and Sm and the hybridized exchange field from Tb to Tm. Cone angles are in degrees from $c$. Temperature pairs give the onset and completion of reorientation. A single temperature marks alignment with $c$. The root-mean-square (rms) deviations of $K_1(T)$ from experiment are in MJ\,m$^{-3}$ over 50--700~K. The experimental angles~\cite{boust22,zhao91} and $K_1(T)$ data~\cite{boust22,ermolenko76} are shown in Figs.~\ref{fig:theta} and~\ref{fig:k1}, respectively.}
\label{tab:model}
\begin{ruledtabular}\begin{tabular}{llrlrlrlrl}
 & \multicolumn{2}{c}{Hartree} & \multicolumn{2}{c}{PBE} & \multicolumn{2}{c}{screened} & \multicolumn{2}{c}{hybridized} & \\
R & state, $T$ (K) & rms & state, $T$ (K) & rms & state, $T$ (K) & rms & state, $T$ (K) & rms & measured\\\hline
Pr & plane, 385/405 & 8.5 & plane, 215/270 & 4.9 & cone 42, 140 & 2.1 & cone 28, 140 & 2.6 & cone 23, 115\\
Nd & plane, 315/365 & 3.0 & cone 69, 265 & 4.7 & cone 59, 165 & 8.5 & plane, 260/295 & 1.5 & plane, 232/282\\
Sm & axis & 15.0 & axis & 8.9 & axis & 3.0 & axis & 3.1 & axis\\
Tb & plane, $>$880 & 13.4 & plane, $>$880 & 9.0 & plane, 615 & 3.8 & plane, 505/510 & 2.0 & plane, 395/412\\
Dy & plane, $>$880 & 9.9 & plane, 710/715 & 6.8 & plane, 450/470 & 2.4 & plane, 360/380 & 0.9 & plane, 300/352\\
Ho & plane, 290/330 & 4.0 & plane, 210/280 & 2.7 & cone 83, 205 & 1.5 & cone 80, 160 & 1.9 & cone 65, 172\\
Er & axis & -- & axis & -- & axis & -- & axis & -- & axis\\
Tm & axis & -- & axis & -- & axis & -- & axis & -- & axis
\end{tabular}\end{ruledtabular}
\end{table*}

\subsection{Valence relaxation, multiplet mixing and exchange field}\label{sec:inside}
Valence relaxation lowers the energy for magnetization along $c$ relative to $a$ in every compound in Table~\ref{tab:si}. The sign of $E(a)-E(c)$ is unchanged. Its magnitude changes by about 1--5\% for most ions and 11\% for Pr. The XC contribution changes by about 0.01~meV.

\begin{table}[tb]\centering\small
\caption{Single-ion energy difference $E(a)-E(c)$ (meV/f.u.) for the electrostatic interaction with the aspherical 4f charge. The last column gives the self-consistent energy difference divided by the first-order value. These calculations use pseudopotentials without f projectors and serve only to estimate the relative size of the valence response.}
\label{tab:si}
\begin{ruledtabular}\begin{tabular}{lrrr}
R & first order & self-consistent & ratio\\\hline
Pr & $-$13.00 & $-$11.56 & 0.890\\
Nd & $-$7.30 & $-$7.10 & 0.973\\
Sm & 14.31 & 14.79 & 1.033\\
Tb & $-$24.95 & $-$23.78 & 0.953\\
Dy & $-$29.28 & $-$28.31 & 0.967\\
Ho & $-$14.01 & $-$13.92 & 0.994\\
Er & 13.02 & 13.12 & 1.008\\
Tm & 31.46 & 32.20 & 1.024
\end{tabular}\end{ruledtabular}
\end{table}

Restricting the ion to its ground $J$ multiplet changes NdCo$_5$ from an easy plane to a $67^\circ$ cone, raises the temperature at which the moment reaches $c$ from 510 to 595~K in TbCo$_5$ and lowers $K_1$ of SmCo$_5$ at 4~K from 34.8 to 25.5~MJ\,m$^{-3}$ (Table~\ref{tab:approx}). The exchange splitting $2\mu_BB_{\rm ex}$ ranges from 14 to 50~meV. In Sm the free-ion separation between the $J=5/2$ and $J=7/2$ multiplets is only 0.12~eV, and the ground state contains about 5\% of the higher multiplets. In Nd this admixture is 1--3\%.

The easy cones in PrCo$_5$ and HoCo$_5$ arise from competition among the terms of ranks 2, 4 and 6. With rank 2 alone the moments of PrCo$_5$ and HoCo$_5$ lie in the basal plane at low temperature, and NdCo$_5$ has a $72^\circ$ cone.

With the LSDA field of the 4f core instead of the hybridized field, the reorientation temperatures of the heavy rare-earth compounds are higher by 45--105~K. A change of the field by 10\% shifts the temperature by 55~K in TbCo$_5$, 40--45~K in DyCo$_5$, 25--30~K in NdCo$_5$ and PrCo$_5$ and 15~K in HoCo$_5$. For the light rare earths a field reduced by 9\% lowers the reorientation temperatures by 25~K and $K_1$ of SmCo$_5$ at 4~K by 1.4~MJ\,m$^{-3}$.

The temperature dependence of $K_{\rm val}$ is the least certain input for TbCo$_5$. Calculations for YCo$_5$ and TbCo$_5$ with disordered Co moments give powers of $m$ between 3 and 4.4. The higher power raises the reorientation temperature of TbCo$_5$ by 90~K, that of DyCo$_5$ by 35~K and that of NdCo$_5$ by 15~K. With $B_{\rm ex}\propto m$ instead of $m^{1.2}$ the temperatures of TbCo$_5$ and DyCo$_5$ increase by 15 and 10~K. The anisotropy $\alpha$ of the exchange field changes the temperatures by at most 15~K when the anisotropy at zero temperature is kept fixed.

The CF parameters of Table~\ref{tab:scr} refer to the spin channel of the saturated 4f spin. For the other channel $A_2^0\rl{2}$ with screened exchange is more negative by 27, 39 and 50~K for Pr, Nd and Sm and less negative by 64, 55, 47, 37 and 29~K from Tb to Tm. In the ground states of PrCo$_5$, NdCo$_5$ and SmCo$_5$ the spin projection is 0.71, 0.86 and 0.88 of $S$. In the heavy rare-earth compounds it exceeds 0.98 of $S$. A CF that depends linearly on the spin projection, $A_l^m\to A_l^m+\Delta A_l^m(\hat{\mathbf n}\cdot\mathbf S/S-1)$ with $2\Delta A_l^m$ equal to the difference between the two channels, lowers the reorientation temperatures of PrCo$_5$ and NdCo$_5$ by 10~K, raises those of TbCo$_5$ and DyCo$_5$ by 15 and 10~K and lowers $K_1$ of SmCo$_5$ at 4~K by 0.7~MJ\,m$^{-3}$. We do not include this term in the model. Reversing the 4f spin in the self-consistent calculation changes $A_2^0\rl{2}$ by 7--21~K. The CF is therefore insensitive to the size of the 4f spin moment in the core.

\begin{table*}[t]\centering\small
\caption{Low-temperature easy direction and temperature (K) at which the moment reaches $c$. Cone angles are in degrees from $c$. The reference is the hybridized calculation of Table~\ref{tab:model}. The next columns change the multiplet basis, the CF rank, the exchange field, the power of $m$ in $K_{\rm val}(T)$, the 4f--valence exchange or the CF, one at a time. The other exchange field is 0.91 of the value used for Pr, Nd and Sm and the LSDA field of the 4f core for the other compounds. The column ``total energy'' uses $A_2^0\rl{2}$ and $A_6^6\rl{6}$ from the total energies with the 4f electrons in the valence (Table~\ref{tab:scr}). The last row gives $K_1$ of SmCo$_5$ at 4~K in MJ\,m$^{-3}$.}
\label{tab:approx}
\begin{ruledtabular}\begin{tabular}{lllllllll}
R & reference & ground $J$ only & rank 2 only & other $B_{\rm ex}$ & $K_{\rm val}\propto m^{4.4}$ & PBE exchange & total energy & measured\\\hline
Pr & cone 28, 140 & cone 31, 135 & plane, 110 & cone 24, 115 & cone 28, 145 & cone 29, 175 & plane, 230 & cone 23, 115\\
Nd & plane, 295 & cone 67, 210 & cone 72, 100 & plane, 270 & plane, 310 & plane, 325 & plane, 300 & plane, 282\\
Sm & axis & axis & axis & axis & axis & axis & axis & axis\\
Tb & plane, 510 & plane, 595 & plane, 505 & plane, 615 & plane, 600 & plane, 520 & plane, 470 & plane, 412\\
Dy & plane, 380 & plane, 410 & plane, 385 & plane, 470 & plane, 415 & plane, 390 & plane, 375 & plane, 352\\
Ho & cone 80, 160 & cone 81, 165 & plane, 150 & cone 83, 205 & cone 80, 160 & cone 83, 165 & cone 75, 160 & cone 65, 172\\
Er & axis & axis & axis & axis & axis & axis & axis & axis\\
Tm & axis & axis & axis & axis & axis & axis & -- & axis\\
\hline
Sm, $K_1$(4\,K) & 34.8 & 25.5 & 28.5 & 33.3 & 34.8 & 37.7 & 41.1 & 29.5
\end{tabular}\end{ruledtabular}
\end{table*}

\subsection{\texorpdfstring{SmCo$_5$ excitation spectrum}{SmCo5 excitation spectrum}}\label{sec:smspec}
Inelastic neutron scattering resolves two Sm excitations in SmCo$_5$~\cite{tils99}. The 31~meV transition lies within the $^6H_{5/2}$ multiplet. The 166~meV transition reaches the lowest state of $^6H_{7/2}$ and depends also on the free-ion spin--orbit splitting. Table~\ref{tab:smspec} also lists the $^6H_{5/2}$ energies from a fit to the magnetic form factor~\cite{givord79} and the DFT+Hubbard-I energies~\cite{delange17}.

\begin{table*}[t]\centering\small
\caption{SmCo$_5$ excitation energies (meV) for $B_{\rm ex}\parallel c$, measured from the ground state. The neutron peaks~\cite{tils99}, form-factor fit~\cite{givord79} and DFT+Hubbard-I energies are quoted as in Table~VI of Ref.~\cite{delange17}. A dash denotes an unreported energy. This work: $B_{\rm ex}=321$~T and the CF with screened exchange (Table~\ref{tab:scr}), without and with the rank-6 covalent terms of Sec.~\ref{sec:cov}. The first six levels are predominantly $^6H_{5/2}$ and the last is predominantly $^6H_{7/2}$.}
\label{tab:smspec}
\begin{ruledtabular}\begin{tabular}{crrrrr}
Level & Neutron & Form-factor & DFT+Hubbard-I & \multicolumn{2}{c}{This work}\\\cline{5-6}
 & scattering & fit & & screened & with rank 6\\\hline
1 & 0 & 0 & 0 & 0 & 0\\
2 & 31 & 28 & 33 & 31.8 & 33.4\\
3 & -- & 47 & 52 & 57.5 & 55.4\\
4 & -- & 73 & 71 & 83.1 & 85.3\\
5 & -- & 91 & 86 & 108.2 & 108.8\\
6 & -- & 109 & 95 & 132.0 & 126.9\\\hline
7 & 166 & -- & 188 & 166.4 & 170.8
\end{tabular}\end{ruledtabular}
\end{table*}

\begin{figure*}[p]
\centering
\includegraphics[width=\textwidth,height=0.84\textheight,keepaspectratio]{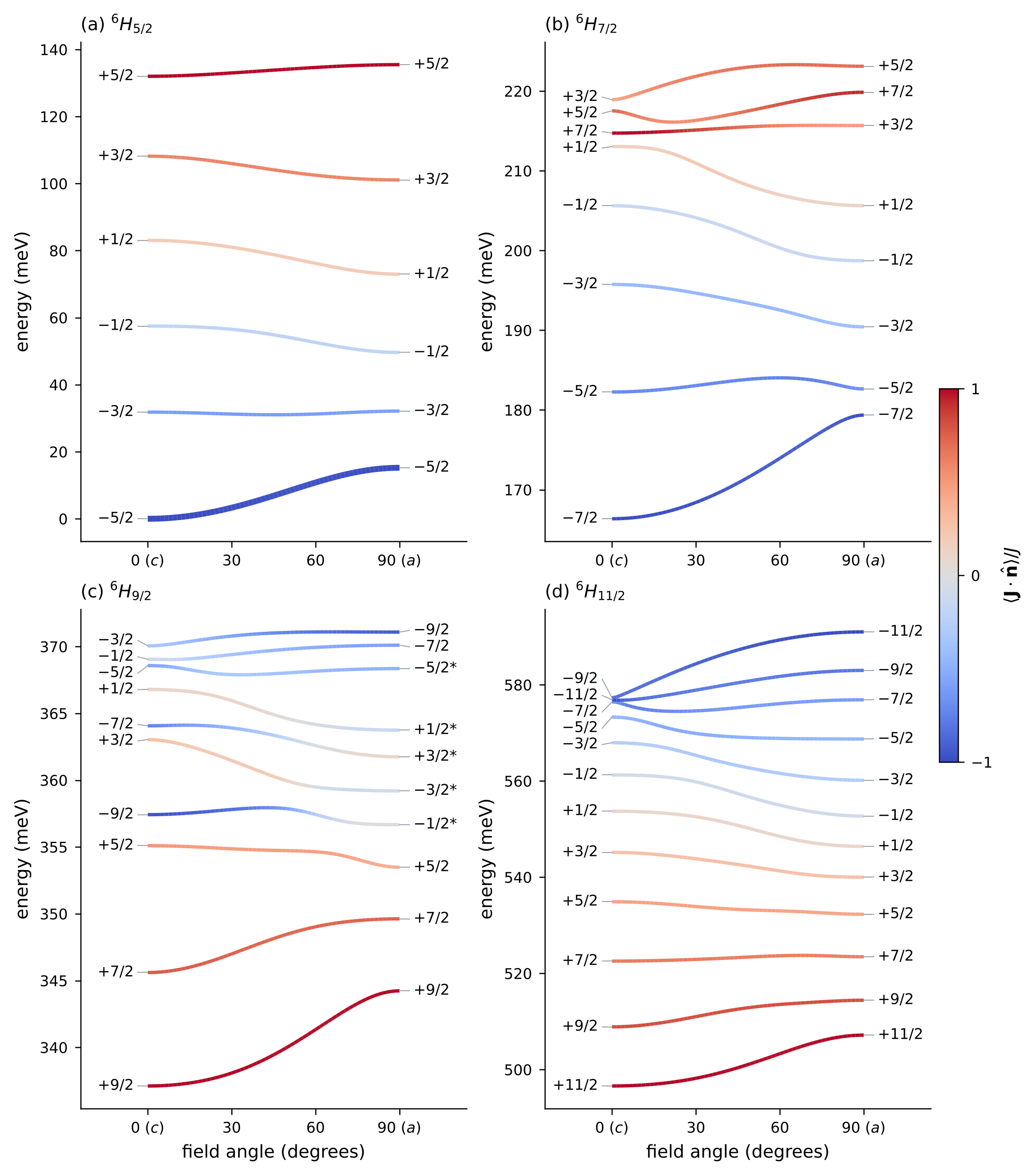}
\caption{Sm$^{3+}$ levels in SmCo$_5$ at $T=0$ as the 321~T exchange field rotates from $c$ to $a$ in the $ac$ plane, for the CF with screened exchange without rank-6 covalent terms. Panels (a)--(d) show the lowest 36 states of $^6H$ grouped by dominant $J$. The energy scales differ, but all panels use $E_0(c)=0$. The thick curve gives the ground-state energy, with $\Delta E_0=E_0(a)-E_0(c)=+15.2$~meV. Color shows the mean projection $\langle\mathbf J\cdot\hat{\mathbf n}\rangle/J$ along the field. At each endpoint, $M$ labels the largest $|J,M\rangle$ component in this direction. An asterisk indicates that its weight is below 50\%.}
\label{fig:smlevels}
\end{figure*}

For the spectrum in Table~\ref{tab:smspec} we set $3.5\lambda=120$~meV in Eq.~(\ref{eq:H}) to match the free-ion gap of Sec.~\ref{sec:inside}. For each transition from the ground state we evaluate the magnetic dipole strength $\sum_{\alpha=x,y,z}|\langle i|L_\alpha+2S_\alpha|0\rangle|^2$ at $T=0$. With the screened CF the two strongest transitions occur at 31.8 and 166.4~meV, with strengths 0.64 and 4.63. Both energies agree with the neutron peaks. With the rank-6 covalent terms the two lines move to 33.4 and 170.8~meV, and the transition at 127~meV acquires a strength of 0.64, as large as that of the lowest one. Only the peaks at 31 and 166~meV were reported~\cite{tils99}. The neutron spectrum therefore gives no support for a rank-6 covalent term of the calculated size in SmCo$_5$. The total energies of Sec.~\ref{sec:det} give a smaller in-plane term, $A_6^6\rl{6}=649$~K. With this value the same transition has a strength of 0.19, less than one third of that of the lowest one, and $K_1$ changes by less than 2~MJ\,m$^{-3}$. The following analysis and Fig.~\ref{fig:smlevels} use the screened CF without rank-6 covalent terms.

A diagonalization of the atomic Hamiltonian in all 2002 states of $4f^5$ with the mean Sm$^{3+}$ free-ion parameters~\cite{binnemans96} gives a free-ion separation of 128.1~meV. With this gap the upper transition moves to 174.5~meV and the lower one by only 0.3~meV.

With the exchange field alone, the first excitation is at 20.3~meV and the width of $^6H_{5/2}$ is 123.3~meV. The CF raises the first excitation by 11.5~meV and the width by 8.7~meV. The calculated width of 132.0~meV is larger than the 109~meV inferred from the form factor. Reducing $B_{\rm ex}$ to 265~T at fixed CF gives a width of 111~meV but lowers the two transitions to 29.0 and 158.7~meV.

The Sm$^{3+}$ ($4f^5$) ground multiplet is $^6H_{5/2}$ ($S=5/2$, $L=5$, $J=5/2$). The six lowest states in Fig.~\ref{fig:smlevels}(a) retain this assignment for both field directions. Their dominant projections along the field run from $-5/2$ to $+5/2$ in order of increasing energy. The exchange field couples to $\mathbf S$ in Eq.~(\ref{eq:H}). Within a fixed $J$ multiplet the projection of $\mathbf S$ onto $\mathbf J$ is proportional to $J(J+1)+S(S+1)-L(L+1)$. This factor is negative for $J=5/2$ and $7/2$ and positive for $J=9/2$ and $11/2$. Accordingly, the lowest branch changes from negative $M$ in Fig.~\ref{fig:smlevels}(a,b) to positive $M$ in panels (c,d).

The exchange and crystal fields mix states of different $J$, changing the angular dependence of the 4f charge density. Although the $J=5/2$ weight of the ground state is 94--96\%, omitting this mixing lowers $K_1$ at 4~K by 27\% (Table~\ref{tab:approx}).

Rotating the field from $c$ to $a$ raises the ground state by 15.21~meV and the first excited state by only 0.30~meV, so the first excitation energy falls from 31.8 to 16.9~meV. The smaller gap for $a$ gives the first excited state a larger Boltzmann weight and reduces the free-energy cost of rotation. To separate this effect from the decrease of the Co magnetization, we hold $B_{\rm ex}$ at 321~T. At 300~K the six lowest mixed states alone give $F_{4f}(a)-F_{4f}(c)=7.94$~meV, compared with 7.92~meV for all 66 states of $^6H$. The higher multiplets therefore affect the anisotropy at this temperature mainly through $J$ mixing in the lowest six states.

The curvature of the free energy near $c$ determines $K_1$. A rotation through $90^\circ$ also probes the higher anisotropy constants. Near $c$ the coefficients of $\sin^2\vartheta$ for the two lowest levels are $+12.7$ and $-3.1$~meV. The first excited level therefore lowers $K_1$ as its population grows, despite its nearly equal energies at $a$ and $c$. At fixed field the thermal average of the small-angle coefficients over all 66 levels falls from 12.7~meV at zero temperature to 7.6~meV at 300~K. The total $K_1(T)$ in Fig.~\ref{fig:k1} also includes the temperature dependence of the exchange field and the valence anisotropy in Eq.~(\ref{eq:mT}).

\subsection{4f--valence hybridization}\label{sec:cov}
In Pr, Nd and Sm the covalent contributions to $A_6^6\rl{6}$ are $+1472$, $+825$ and $+1210$~K, respectively. Each exceeds the first-order value (Tables~\ref{tab:scr} and~\ref{tab:hyb}).

In NdCo$_5$ the correction raises $A_6^6\rl{6}$ from 270 to 1095~K. DFT+Hubbard-I gives 1134~K~\cite{pourovskii20}, and the fit to the neutron spectrum gives $(1150\pm60)$~K~\cite{passos23}. The stronger in-plane field stabilizes the observed easy plane. On heating, the moment rotates toward $c$ through an easy cone (Fig.~\ref{fig:theta}). At 4~K the correction changes $K_1$ from $-10$ to $-31$~MJ\,m$^{-3}$, close to the measured $-33$~MJ\,m$^{-3}$ (Fig.~\ref{fig:k1}).

In our Brillouin--Wigner calculation~\cite{gunnarsson83} we retain one electron--hole pair. Including the energy shift self-consistently changes the in-plane rank-6 correction by at most 10\% from Pr to Er (Table~\ref{tab:robust}). In Tm the removal ($+76$~K) and addition ($-90$~K) terms nearly cancel, so the net correction changes from $-14$ to $-2$~K. Spin--orbit coupling in the intermediate states~\cite{carnall89} changes the rank-6 correction by at most 2\% for the ions tested.

To test the dependence on the reference state, we repeated the calculation with the 4f level and its hybridization taken from the self-consistent potential of the 4f-core calculation with f projectors, without $U$ on the 4f shell. The same thresholds and multiplets were used (last columns of Table~\ref{tab:hyb}). For Pr and Nd the in-plane rank-6 terms are of the same size as in the DFT+$U$ calculation. The value for Nd is 45\% larger and would raise the reorientation temperature of NdCo$_5$ from 295 to 365~K. For Sm the term is smaller by 40\%. From Tb to Tm the rank-6 terms are below 125~K and change the easy directions and reorientation temperatures very little.

The rank-2 correction is not determined reliably by this approach. In Nd the one-electron estimate is $-141$~K. With full multiplets, removal contributes $+78$~K and addition $-534$~K, giving $-456$~K. For Pr and the heavy rare earths the two calculations in Table~\ref{tab:hyb} differ in sign or size. For Nd and Sm both give a large negative term. Added to the CF of the model, it would raise the reorientation temperature of NdCo$_5$ to 445--460~K and $K_1$ of SmCo$_5$ at 4~K to 50--63~MJ\,m$^{-3}$, compared with the measured 282~K and 29.5~MJ\,m$^{-3}$. In this term the addition channel dominates. For Sm its threshold is only 0.46~eV, and second-order perturbation theory is then not adequate. The total energies of Sec.~\ref{sec:det} contain the hybridization to all orders. They give an $A_2^0\rl{2}$ that is more negative than the first-order PBE value by 47--68~K in NdCo$_5$ and by 38--148~K in SmCo$_5$, depending on the position of the empty 4f levels. A negative rank-2 hybridization term is therefore present, but it is several times smaller than the second-order estimate. We do not include it in the model. Its size is one of the open points for the light rare earths (Sec.~\ref{sec:disc}).

From Tb to Tm we do not add covalent terms to the CF. The in-plane anisotropy of the total energies with the 4f electrons in the valence corresponds to $A_6^6\rl{6}=432$, 267, 149 and 207~K for Tb, Dy, Ho and Er (Sec.~\ref{sec:det}). The first-order values are 298, 249, 193 and 177~K, and with the second-order covalent terms they would be 718, 511, 323 and 377~K. Second-order perturbation theory therefore overestimates the in-plane term of the heavy rare earths several times. The differences between the total-energy and the first-order values, 134, 18, -44 and 30~K, are of the size of the rank-6 terms of the 4f-core calculation in Table~\ref{tab:hyb}. With the rank-6 terms of the DFT+$U$ calculation ErCo$_5$ would have a $15^\circ$ cone instead of the observed easy axis, and HoCo$_5$ an easy plane instead of the cone.

For Pr, Nd and Sm the total energies with the 4f shell held in the Hund's-rule determinant correspond to $A_6^6\rl{6}=1244$, 861 and 649~K. These values are 3.2--4.2 times the first-order ones and amount to 0.67, 0.79 and 0.48 of the values used in the model. The total energies thus confirm a large in-plane hybridization term in the light rare earths and its absence in Dy, Ho and Er, which is the rule used in the model. They also show that second order overestimates this term. The total-energy values depend on the constraining potential (Sec.~\ref{sec:det}), and we keep the second-order terms in the model.

In NdCo$_5$ the rank-6 covalent term must have at least 0.63 of its calculated size to give the observed easy plane at the axial field of the model. With half of the term the moment lies on a $76^\circ$ cone and reaches $c$ at 220~K. The total energies give 0.65 of the term together with a stronger axial field. With both, the model has an easy plane and the reorientation between 250 and 300~K (Table~\ref{tab:approx}).

For NdCo$_5$ with rank-6 covalency, the saturated $|J,J\rangle$ state gives a $71^\circ$ cone, and mixing within the ground multiplet at the calculated exchange field a $67^\circ$ cone. Only mixing with excited multiplets gives the observed easy plane (Table~\ref{tab:jmix}). In PrCo$_5$ the saturated state gives an easy plane, and the finite exchange field is necessary for the observed cone.

\begin{table*}[t]\centering\small
\caption{Covalent contributions to the axial rank-2 and in-plane rank-6 CF parameters (K) at the measured removal and addition thresholds $\Delta_\pm$ (eV)~\cite{lang81}. For each rank we compare one-electron intermediate states, full multiplets and full multiplets with bare atomic 4f projections, all with the 4f states of the DFT+$U$ calculation. The columns ``4f core'' use full multiplets and the potential of the 4f-core calculation. The terms used for Pr, Nd and Sm are those of the DFT+$U$ calculation with multiplets, together with $A_6^0\rl{6}=70$, 29 and 33~K.}
\label{tab:hyb}
\begin{ruledtabular}\begin{tabular}{lrrrrrrrrrr}
 & & & \multicolumn{4}{c}{hybridization $A_2^0\rl{2}$} & \multicolumn{4}{c}{hybridization $A_6^6\rl{6}$}\\\cline{4-7}\cline{8-11}
R & $\Delta_-$ & $\Delta_+$ & one-el. & mult. & mult., bare & 4f core & one-el. & mult. & mult., bare & 4f core\\\hline
Pr & 3.33 & 2.14 & 269 & 111 & 25 & $-$247 & 1589 & 1472 & 992 & 1505\\
Nd & 4.65 & 1.72 & $-$141 & $-$456 & $-$615 & $-$403 & 889 & 825 & 1051 & 1196\\
Sm & 5.07 & 0.46 & $-$401 & $-$559 & -- & $-$306 & 1415 & 1210 & -- & 696\\
Tb & 2.23 & 2.76 & 96 & 82 & 104 & $-$18 & 355 & 420 & 361 & 122\\
Dy & 3.86 & 1.81 & 114 & 79 & 137 & $-$55 & 203 & 262 & 236 & 49\\
Ho & 4.89 & 1.93 & $-$10 & $-$105 & -- & $-$96 & 113 & 130 & -- & 30\\
Er & 4.70 & 2.15 & $-$165 & $-$183 & -- & 29 & 195 & 200 & -- & 6\\
Tm & 4.57 & 1.10 & $-$95 & $-$120 & -- & $-$27 & $-$9 & $-$14 & -- & $-$16
\end{tabular}\end{ruledtabular}
\end{table*}

\begin{table}[tb]\centering\footnotesize
\caption{Covalent correction to $A_6^6\rl{6}$ (K). The two terms in Eq.~(\ref{eq:heff}) describe removal and addition. Totals and components are rounded independently. BW includes the self-consistent Brillouin--Wigner shift $\delta E$. The relative effect of spin--orbit coupling (SOC) is undefined for Sm within $J=5/2$, where the rank-6 operator vanishes.}
\label{tab:robust}
\begin{ruledtabular}\begin{tabular}{lrrrrrr}
 & \multicolumn{3}{c}{second order} & self-consistent & SOC in & $\delta E$\\\cline{2-4}
R & total & removal & addition & (BW) & virtual states & (eV)\\\hline
Pr & 1472 & 1057 & 415 & 1348 & +0\% & $-$0.61\\
Nd & 825 & 402 & 423 & 773 & +0\% & $-$0.46\\
Sm & 1210 & 675 & 535 & 1301 & -- & $-$0.87\\
Tb & 420 & 475 & $-$54 & 416 & +2\% & $-$0.24\\
Dy & 262 & 313 & $-$51 & 264 & +1\% & $-$0.26\\
Ho & 130 & 164 & $-$33 & 134 & +1\% & $-$0.19\\
Er & 200 & 265 & $-$66 & 208 & +1\% & $-$0.42\\
Tm & $-$14 & 76 & $-$90 & $-$2 & +1\% & $-$0.20
\end{tabular}\end{ruledtabular}
\end{table}

\begin{table}[tb]\centering\small
\caption{Easy direction at $T=0$ for the hybridized calculation of Table~\ref{tab:model}. We compare the saturated state $|J,J\rangle$ along the exchange field, the ground $J$ multiplet in the calculated exchange field and the full Hund's-rule LS term with $J$ mixing. Cone angles are in degrees from $c$.}
\label{tab:jmix}
\begin{ruledtabular}\begin{tabular}{llll}
R & $|J,J\rangle$, $B_{\rm ex}\to\infty$ & ground $J$ & full LS term\\\hline
Pr & plane & cone 31 & cone 28\\
Nd & cone 71 & cone 67 & plane\\
Sm & axis & axis & axis\\
Tb & plane & plane & plane\\
Dy & plane & plane & plane\\
Ho & cone 81 & cone 81 & cone 80\\
Er & axis & axis & axis\\
Tm & axis & axis & axis
\end{tabular}\end{ruledtabular}
\end{table}

\subsection{Total energies with the 4f electrons in the valence}\label{sec:det}
The single-ion model can be tested against total energies in which the 4f electrons are valence states and their interaction with the other electrons is not expanded in multipoles. We use the LSDA+$U$ calculations of Sec.~\ref{sec:bex} with the moment along $c$, along $a$ and along the direction $b$ in the basal plane perpendicular to $a$, which is equivalent by symmetry to the direction at $30^\circ$ from $a$. The difference $E(a)-E(c)$ depends on the CF parameters with $m=0$, and $E(b)-E(a)$ is proportional to $A_6^6\rl{6}$. In GdCo$_5$, where the 4f shell is spherical, $E(b)-E(a)=0.14$~meV/f.u. We subtract this value from the in-plane energies of the other compounds and the valence part of 1.1--1.4~meV from $E(a)-E(c)$.

For more than half filling the ground state $|J,J\rangle$ with $J=L+S$ is a single Slater determinant. In the calculations for Tb, Dy, Ho and Er the 4f shell keeps this state after the constraining potential is removed, for all three directions. The spin and orbital moments inside the rare-earth sphere are 5.87 and 2.93--2.97~$\mu_B$ for Tb, 4.85--4.86 and 4.96--4.97~$\mu_B$ for Dy, 3.84--3.85 and 5.97--5.98~$\mu_B$ for Ho and 2.90 and 5.95~$\mu_B$ for Er. The 4f part of $E(a)-E(c)$ is $-20.5$, $-25.7$, $-12.5$ and $+12.9$~meV. The single-ion model with the screened CF of Table~\ref{tab:scr} gives $-23.1$, $-26.4$, $-12.4$ and $+11.9$~meV for the same state. The two calculations agree within 3\% for Dy and Ho. The model value is larger by 13\% for Tb and smaller by 8\% for Er. The total energies correspond to $A_2^0\rl{2}=-250$, $-284$, $-331$ and $-342$~K, within 32~K of the screened values. With the constraining potential kept, the corresponding values for Tb, Ho and Er are $-270$, $-326$ and $-295$~K.

For the same four compounds $E(b)-E(a)$ is $+1.01$, $-2.54$, $+3.14$ and $-4.02$~meV before the subtraction of the GdCo$_5$ value. These energies correspond to $A_6^6\rl{6}=432$, 267, 149 and 207~K, compared with 298, 249, 193 and 177~K in the model. For Dy, Ho and Er the two sets agree within 44~K. The value for Tb is larger than that of the model. In TbCo$_5$ the in-plane energy is the smallest of the four, and a change of 0.1~meV corresponds to 50~K, so this value is the least accurate. The in-plane energy of TbCo$_5$ does not change when the constraining potential is kept, so the difference does not come from the hybridization of the 4f states. The 4f radial function of the LSDA+$U$ calculation is more extended than the function of the model. Its $\langle r^6\rangle$ is larger by 29\% for Tb and by 9--13\% for Dy, Ho and Er, and its $\langle r^2\rangle$ by 9\% and 4--5\%. This accounts for most of the larger $A_6^6\rl{6}$ of Tb. For rank 2 the same difference would increase the model value of TbCo$_5$ further, so the axial term of this compound is confirmed only within about 20\%.

For less than half filling the determinant with the maximal projections of $\mathbf L$ and $\mathbf S$ is not an eigenstate of $\mathbf J^2$. The quadrupole moment of $|J,J\rangle$ is 0.88, 0.87 and 0.62 of that of the determinant for Pr, Nd and Sm, and the ratios for the ranks 4 and 6 are smaller. The operators of the model reproduce the ratios in Table~I of Ref.~\cite{ke25}. The exchange field mixes the $J$ multiplets and restores a part of the difference. In SmCo$_5$ the ground state has a $J=5/2$ weight of 94\%, but its quadrupole moment along $c$ is 0.83 of that of the determinant, and its spin projection is $0.88\,S$ instead of $(5/7)S$. Scaling the anisotropy of the determinant by 13/21, the ratio for $|5/2,5/2\rangle$~\cite{ke25}, therefore underestimates the rank-2 anisotropy of Sm in SmCo$_5$ by one quarter.

We held the 4f shell of Pr, Nd and Sm in this determinant with the constraining potential of Eq.~(\ref{eq:w}), with $D=8.2$~eV, and calculated the total energies for the three directions, with $U=5.5$, 6.4 and 5.5~eV. The constraining potential lowers the occupied 4f orbitals of the determinant and raises the empty ones, which adds 8.2~eV to their separation. The 4f radial functions of these calculations agree with the function of the model within 3\% in $\langle r^2\rangle$ and 4\% in $\langle r^6\rangle$. The 4f part of $E(a)-E(c)$ is $-17.3$, $-12.3$ and $+30.0$~meV for PrCo$_5$, NdCo$_5$ and SmCo$_5$, and $E(b)-E(a)$ is $-12.3$, $+17.4$ and $+6.7$~meV. For SmCo$_5$ Ke \emph{et al.}\ obtained about 25~meV/f.u.\ for the complete anisotropy with $U=10$~eV~\cite{ke25}. For the same determinant the single-ion model with the screened CF gives $-7.9$, $-7.4$ and $+19.7$~meV for $E(a)-E(c)$ and $-3.9$, $+5.4$ and $+1.6$~meV for $E(b)-E(a)$. With the rank-6 covalent terms the in-plane energies of the model become $-18.7$, $+22.0$ and $+13.7$~meV. The in-plane energies from the total energies lie between the two sets of model values. They correspond to $A_6^6\rl{6}=1244$, 861 and 649~K, compared with 1863, 1095 and 1366~K in the model with covalent terms and 391, 270 and 156~K without them (Sec.~\ref{sec:cov}). The axial energies correspond to $A_2^0\rl{2}=-186$, $-256$ and $-348$~K. These values are more negative than the first-order PBE values for the same 4f function, $-123$, $-207$ and $-275$~K, and than the screened values, $-77$, $-156$ and $-219$~K.

The results for the light rare earths depend on the constraining potential. When it adds 4.1, 8.2 and 16.3~eV to the separation of the occupied and empty 4f orbitals, $A_6^6\rl{6}$ of NdCo$_5$ is 941, 861 and 719~K and $A_2^0\rl{2}$ is $-274$, $-256$ and $-253$~K. For SmCo$_5$ the values are 739, 649 and 542~K and $-423$, $-348$ and $-313$~K. Both terms decrease in magnitude when the empty 4f levels move away from the Fermi level, as expected for hybridization. The axial term of SmCo$_5$ changes by 111~K over this range. In this compound the empty 4f level lies closest to the Fermi level (Table~\ref{tab:hyb}), and the rank-2 hybridization is the strongest. At $D=27.2$~eV $A_6^6\rl{6}$ of SmCo$_5$ decreases further to 471~K, but $A_2^0\rl{2}$ returns to $-369$~K. A potential of this strength distorts the 4f orbitals (Sec.~\ref{sec:con}), and we do not use it.

With the CF from the total energies the single-ion model gives the observed easy directions of the heavy rare-earth compounds, and the moment reaches $c$ at 470, 375 and 160~K in TbCo$_5$, DyCo$_5$ and HoCo$_5$ (Table~\ref{tab:approx}). These temperatures are as close to the measured 412, 352 and 172~K as those of the reference model or closer. NdCo$_5$ has an easy plane and a reorientation between 250 and 300~K. For SmCo$_5$, however, $K_1$ is 41.1 and 26.7~MJ\,m$^{-3}$ at 4 and 300~K, 39\% and 49\% above experiment, and PrCo$_5$ has an easy plane instead of the cone. The measured anisotropies of SmCo$_5$ and PrCo$_5$ require the weaker axial field of the calculation with screened exchange. The total energies use LSDA for the exchange between the 4f shell and the valence electrons and do not test the screened exchange. They include the rank-2 hybridization, whose size depends on the position of the 4f levels. The weaker axial field of PrCo$_5$ and SmCo$_5$ in Table~\ref{tab:scr} is therefore not confirmed by an independent calculation.

\subsection{Constraints on the 4f shell in LSDA+\texorpdfstring{$U$}{U}}\label{sec:con}
Table~\ref{tab:con} compares the determinant potential of Eq.~(\ref{eq:w}) with the moment constraint of Eq.~(\ref{eq:emom}) and with calculations without a constraint. SmCo$_5$ represents the light rare earths, with an empty 4f level close to the Fermi level, and TbCo$_5$ the heavy ones, where the determinant is the ground state $|J,J\rangle$.

\begin{table*}[t]\centering\small
\caption{Constraints on the 4f shell in LSDA+$U$ total-energy calculations. $D$ is the constant of the determinant potential, Eq.~(\ref{eq:w}), and $c_S$ and $c_L$ are the constants of the moment constraint, Eq.~(\ref{eq:emom}), all in eV. The state is given for the moment along $c$: holes in the orbitals of the determinant, electrons in the other 4f orbitals, and the magnitudes of the 4f spin and orbital moments inside the sphere ($\mu_B$). $\Delta E$ is the energy relative to the calculation with $D=8.2$~eV (eV). The energy differences between the directions are in meV/f.u.\ and include the valence part. No energy includes the constraint terms. The rows without a constraint give the state reached after the potential with $D=8.2$~eV is removed. For SmCo$_5$ the calculation without a constraint does not converge for the moment along $a$. Dashes in the last column: not calculated.}
\label{tab:con}
\begin{ruledtabular}\begin{tabular}{lccccccc}
Constraint & holes & other & $M_S$ & $M_L$ & $\Delta E$ & $E(a)-E(c)$ & $E(b)-E(a)$\\
\hline
\multicolumn{8}{l}{SmCo$_5$, $U=5.5$~eV}\\
none & 0.156 & 0.504 & 5.25 & 3.46 & $-$0.37 & -- & --\\
$D=0.5$ & 0.102 & 0.324 & 5.13 & 4.09 & $-$0.35 & 45.4 & --\\
$D=1.4$ & 0.079 & 0.180 & 5.01 & 4.54 & $-$0.27 & 47.5 & 12.6\\
$D=2.7$ & 0.064 & 0.090 & 4.95 & 4.80 & $-$0.18 & 42.8 & 8.2\\
$D=4.1$ & 0.056 & 0.062 & 4.94 & 4.87 & $-$0.12 & 37.5 & 7.6\\
$D=8.2$ & 0.043 & 0.034 & 4.95 & 4.93 & 0 & 31.3 & 6.7\\
$D=16.3$ & 0.028 & 0.020 & 4.96 & 4.96 & $+$0.17 & 28.4 & 5.6\\
$D=27.2$ & 0.013 & 0.014 & 4.98 & 4.99 & $+$0.40 & 33.4 & 4.9\\
$c_L=8.2$ & 0.081 & 0.107 & 4.88 & 4.92 & $-$0.14 & 30.1 & --\\
$c_L=27.2$ & 0.080 & 0.110 & 4.86 & 4.97 & $-$0.11 & 31.8 & --\\
$c_S=c_L=8.2$ & 0.067 & 0.096 & 4.92 & 4.90 & $-$0.14 & 30.8 & --\\
$c_S=c_L=27.2$ & 0.053 & 0.087 & 4.93 & 4.95 & $-$0.07 & 31.7 & 8.4\\
\hline
\multicolumn{8}{l}{TbCo$_5$, $U=5.0$~eV}\\
none & 0.105 & 0.083 & 5.86 & 2.92 & $-$0.15 & $-$20.9 & --\\
$D=1.4$ & 0.077 & 0.052 & 5.90 & 2.95 & $-$0.13 & $-$22.4 & --\\
$D=8.2$ & 0.041 & 0.020 & 5.96 & 2.96 & 0 & $-$21.1 & --\\
$D=27.2$ & 0.002 & 0.009 & 5.99 & 2.99 & $+$0.42 & $-$28.0 & --\\
$c_L=8.2$ & 0.099 & 0.079 & 5.85 & 2.98 & $-$0.14 & $-$22.4 & --\\
$c_S=c_L=27.2$ & 0.065 & 0.036 & 5.93 & 2.97 & $-$0.09 & $-$22.2 & --
\end{tabular}\end{ruledtabular}
\end{table*}

Without a constraint the determinant is not a self-consistent solution for SmCo$_5$. When the potential is removed from the converged state with the moment along $c$, the 4f occupation rises from 4.99 to 5.35 electrons. One orbital outside the determinant acquires an occupation of 0.42, and the orbital moment falls from 4.93 to 3.46~$\mu_B$. A calculation that starts from the occupation matrix of the determinant without the potential ends in the same state. With the moment along $a$ neither calculation converges in 80 iterations, and they end with 5.54 and 5.33 4f electrons. The state reached along $c$ lies 0.37~eV below the determinant, so in LSDA+$U$ with this $U$ the Hund's-rule determinant of Sm is not the state of lowest energy. Energy differences between directions obtained without a constraint then compare different states of the shell. In TbCo$_5$ the shell remains in the determinant after the potential is removed, with 0.10 holes in its orbitals and 0.08 electrons in the other 4f orbitals.

With the determinant potential and $D=8.2$~eV the calculations for SmCo$_5$ converge from the atomic densities in 19--26 iterations for the three directions. For $D\ge4.1$~eV the orbitals of the determinant have at most 0.06 holes, and the other 4f orbitals contain at most 0.06 electrons. Both numbers decrease with $D$. For $D\le2.7$~eV an orbital outside the determinant is partly occupied, and the orbital moment decreases to 4.09~$\mu_B$ at 0.5~eV. The derivative of the constrained functional with respect to $D$ is the deviation in Eq.~(\ref{eq:dev}). For the moment along $c$ the integral of the calculated deviation from $D=0.5$ to 27.2~eV is 1.000~eV, and the functional changes by 1.000~eV. For the moment along $a$ both numbers are 0.959~eV.

The energy without the constraint term rises by 0.74~eV over this range of $D$. The energy differences between the directions change much less. $E(a)-E(c)$ decreases from 47~meV at $D=1.4$~eV to 28~meV at 16.3~eV, and $E(b)-E(a)$ from 12.6 to 5.6~meV. In this range the potential moves the empty 4f levels away from the Fermi level and reduces the hybridization. At 27.2~eV $E(a)-E(c)$ of SmCo$_5$ increases again to 33~meV, and that of TbCo$_5$ changes from $-21$ to $-28$~meV. The potential acts only inside the rare-earth sphere. At this strength the number of 4f electrons in the sphere increases by 0.01 for Sm and by 0.03 for Tb, and the energy by 0.4~eV, which indicates that the 4f orbitals are contracted into the sphere. We therefore do not use $D$ above 16~eV. For TbCo$_5$ the results for 1.4 and 8.2~eV agree with those of the unconstrained state within 1.6~meV.

Two tests clarify the origin of the dependence on $D$ in SmCo$_5$. With the constraint term included, $E(a)-E(c)$ is 27.9, 21.6, 13.6 and 2.9~meV for $D=4.1$, 8.2, 16.3 and 27.2~eV. The term $E_D$ depends on the direction of the moment, because the number of 4f electrons outside the determinant does, and it grows with $D$. It must be excluded from the anisotropy. In the second test we raised $U$ by 4.1~eV and lowered $D$ by the same amount, to 4.1~eV. For $\hat n=\hat P$ the potential on the 4f orbitals is then unchanged. The state is the same: ${\rm Tr}[\hat n(1-\hat n)]$ is 0.072 for the moment along $c$ and 0.070 along $a$ in both calculations. $E(a)-E(c)$, however, is 26.4 instead of 31.3~meV. The difference of 4.9~meV is the direction dependence of the $+U$ energy of the deviation from the determinant, $\tfrac12U\,{\rm Tr}[\hat n(1-\hat n)]$, for the added 4.1~eV, which is 4.6--4.8~meV. This energy is part of the LSDA+$U$ energy, whereas the corresponding part of $E_D$ is not counted. For a hybridized 4f shell the anisotropy from LSDA+$U$ total energies thus depends on the position of the 4f levels and also on the energy assigned to the deviation from the determinant. In SmCo$_5$ the two effects change $E(a)-E(c)$ by about 5~meV, or 15--20\%.

Continued from the state with $D=8.2$~eV, the moment constraint holds the orbital moment of Sm at 4.90--4.97~$\mu_B$ and gives $E(a)-E(c)=30.1$--31.8~meV, compared with 31.3~meV for the determinant potential. For TbCo$_5$ the two constraints agree within 1.4~meV. When both hold the shell in the same state, the anisotropy does not depend on the form of the constraint. The in-plane energy of SmCo$_5$ with the moment constraint, 8.4~meV, is close to the values of 8.2 and 7.6~meV for the determinant potential with $D=2.7$ and 4.1~eV.

The two constraints differ in three respects. First, in SmCo$_5$ the moment constraint leaves 0.09--0.11 electrons in 4f orbitals outside the determinant, about three times more than the determinant potential with $D=8.2$~eV. It requires an orbital field $h_L$ of 0.65--1.3~eV and a spin field of up to 1.8~eV. The orbital field acts in both spin channels. It raises the highest occupied orbital, $m=1$, by $h_L$ and lowers the empty minority orbital with $m=-3$ by $3h_L$, so that some empty 4f levels move toward the Fermi level. Second, the two moments do not define the state. With the orbital constraint alone, a calculation started from the atomic densities converged after 75 iterations to $M_L=4.98$ and $M_S=2.88~\mu_B$. This state has one reversed spin and lies 2.1~eV above the determinant. Third, the fields depend on the occupation matrix and are converged together with it. Continued from the same state, the calculations with the moment constraint take 14--33 iterations and those with the determinant potential and $D\ge2.7$~eV take 12--14.

For more than half filling the determinant potential is needed only to reach the state, and the result does not depend on it. For less than half filling it must be kept. We use $D=8.2$~eV, inside the range of 4--16~eV in which the shell is in the determinant and its orbitals are not distorted. The variation of the results over this range gives the uncertainty of the total energies of the light rare earths in Sec.~\ref{sec:det}.

\subsection{\texorpdfstring{NdCo$_5$ excitations and spin reorientation}{NdCo5 excitations and spin reorientation}}\label{sec:ndlevels}
The Nd$^{3+}$ ground state favors the basal plane, whereas the Sm$^{3+}$ ground state favors $c$. The Nd$^{3+}$ ($4f^3$) ground multiplet is $^4I_{9/2}$ ($L=6$, $S=3/2$, $J=9/2$). We retain all 52 states of $^4I$ and set $5.5\lambda$ equal to the measured free-ion $^4I_{11/2}$--$^4I_{9/2}$ separation of 235.2~meV~\cite{wyart06}.

The CF coefficients $A_l^m\rl{l}$ in the order $(20,40,60,66)$ are $(-156,-28,38,1095)$~K, including the rank-6 covalent terms, and the exchange field is 389~T. The ground state has 99\% $J=9/2$ weight for $B_{\rm ex}\parallel c$ and 97\% for $B_{\rm ex}\parallel a$. Along $a$ the largest component, $|9/2,-9/2\rangle$ quantized along the field, carries only 72\% of the weight. Most of the mixing is therefore between projections within $J=9/2$.

\begin{figure*}[p]\centering
\includegraphics[width=\textwidth,height=0.84\textheight,keepaspectratio]{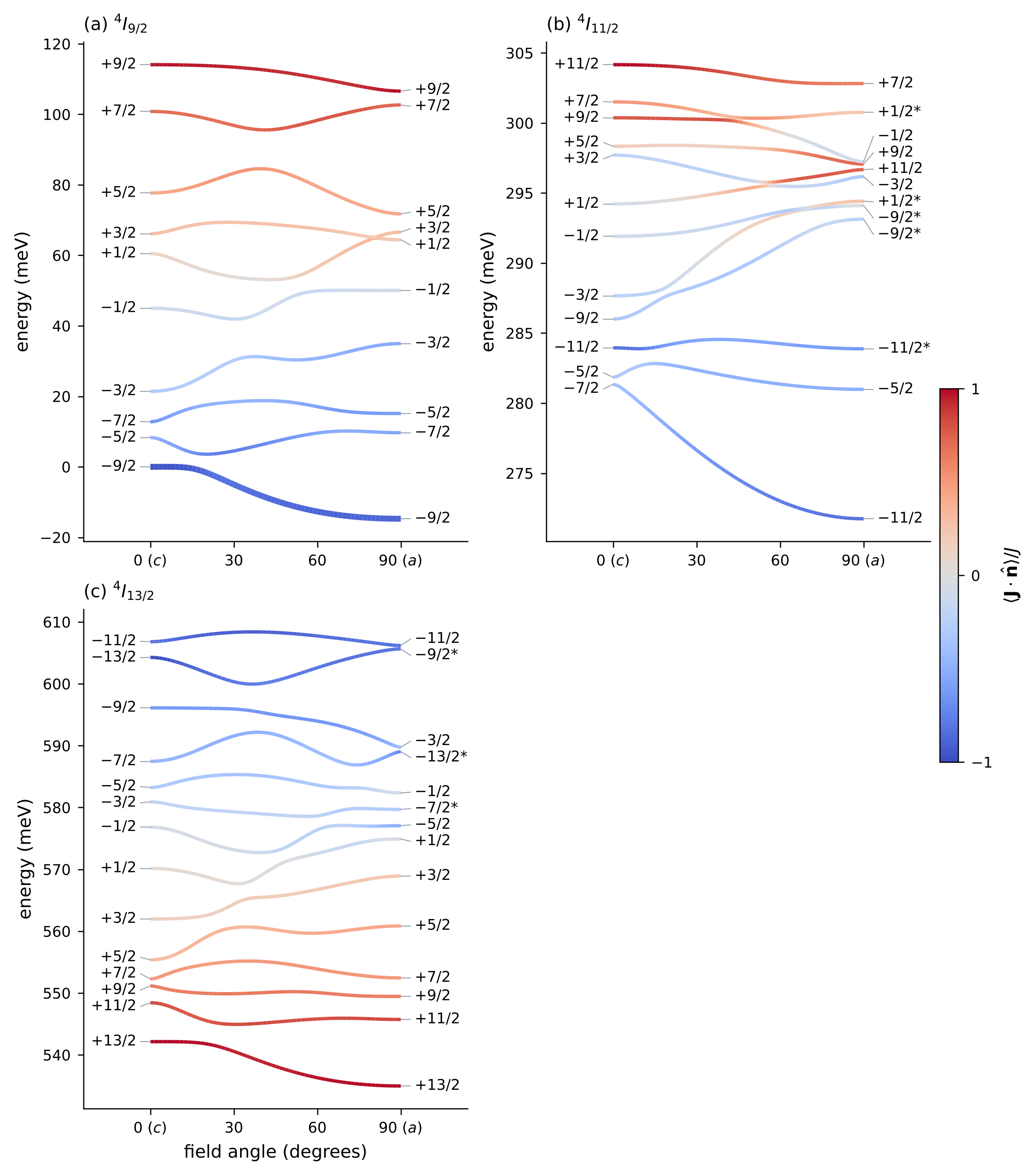}
\caption{Nd$^{3+}$ levels in NdCo$_5$ at $T=0$ as the 389~T exchange field rotates from $c$ to $a$ in the $ac$ plane. Panels (a)--(c) show the lowest 36 states of $^4I$ grouped by dominant $J$. The panels use different energy scales and the same zero, $E_0(c)=0$. The thick curve gives the ground-state energy, with $\Delta E_0=E_0(a)-E_0(c)=-14.7$~meV. Color gives $\langle\mathbf J\cdot\hat{\mathbf n}\rangle/J$ along the field. The labels identify the dominant $M$ along $c$ and $a$ as in Fig.~\ref{fig:smlevels}, with an asterisk for weights below 50\%. In-plane excitation energies are measured from $E_0(a)$.}
\label{fig:ndlevels}
\end{figure*}

In Fig.~\ref{fig:ndlevels}(a) the second and third levels exchange their dominant projections as the field rotates. For $B_{\rm ex}\parallel c$ these are $-5/2$ and $-7/2$, respectively, and for $B_{\rm ex}\parallel a$ the order is reversed. Overlaps between eigenstates at successive angles show that the two levels do not cross. In panel (b) several states between 284 and 301~meV have no single component with more than half the weight.

At 5~K the ordered moment lies in the basal plane. The neutron spectrum shows two broad peaks at 28.9 and 52.9~meV~\cite{passos23}. The calculation gives three magnetic dipole transitions in this range (Table~\ref{tab:ndspec}). The strongest lies 3.2~meV below the upper peak. The two lower transitions have an intensity-weighted mean of 26.8~meV, 2.1~meV below the lower peak. With an exchange field smaller by 9\% the corresponding energies are 48.1 and 25.3~meV, so the neutron spectrum does not support a reduction of the LSDA field in NdCo$_5$. The neutron fit~\cite{passos23} places the two lower levels 0.9~meV apart, compared with 5.5~meV here. The splitting is unresolved in the measured spectrum.

\begin{table}[tb]\centering\small
\caption{NdCo$_5$ excitations at 5~K for $B_{\rm ex}\parallel a$. Energies in meV refer to the in-plane ground state. Levels are numbered in order of increasing energy at $90^\circ$ in Fig.~\ref{fig:ndlevels}(a), starting with 1 for the ground state. The dipole strength is $\sum_\alpha|\langle i|L_\alpha+2S_\alpha|0\rangle|^2$. The neutron peaks are from Ref.~\cite{passos23}. The fitted levels are from Table~V of that work, using the PyCrystalField parameters in its Table~II.}
\label{tab:ndspec}
\begin{ruledtabular}\begin{tabular}{ccccc}
Transition & This work & Dipole strength & Neutron fit & Peak\\\hline
$1\to 2,3$ & 24.4,\ 29.9 & 0.74,\ 0.56 & 28.33,\ 29.25 & 28.9\\
$1\to 4$ & 49.7 & 3.96 & 52.48 & 52.9
\end{tabular}\end{ruledtabular}
\end{table}
At 300~K the moment lies along $c$, and Eq.~(\ref{eq:mT}) reduces the exchange field to 0.94 of its zero-temperature value. With the initial populations at this temperature, the three strongest calculated lines below 100~meV occur at energy losses of 4.7, 12.7 and 23.0~meV. The experiment could not resolve individual peaks below 25~meV~\cite{passos23}. The line at 23.0~meV is the transition from the fourth to the fifth level.

At zero temperature rotation from $c$ to $a$ lowers the Nd energy by 14.73~meV and raises the valence energy by about 4.2~meV. For the field along $c$ the first three excitation energies are only 8.3, 12.8 and 21.4~meV (Fig.~\ref{fig:ndlevels}). Thermal occupation of these levels lowers the free energy more for $c$ than for $a$. At 300~K the Nd contribution to $F(a)-F(c)$ is still negative, but the valence term brings the total to $+0.31$~meV. Keeping only the ten lowest eigenstates in the thermal sum after $J$ mixing changes the Nd contribution by less than 0.01~meV.

\begin{figure*}[t]\centering
\includegraphics[width=\textwidth]{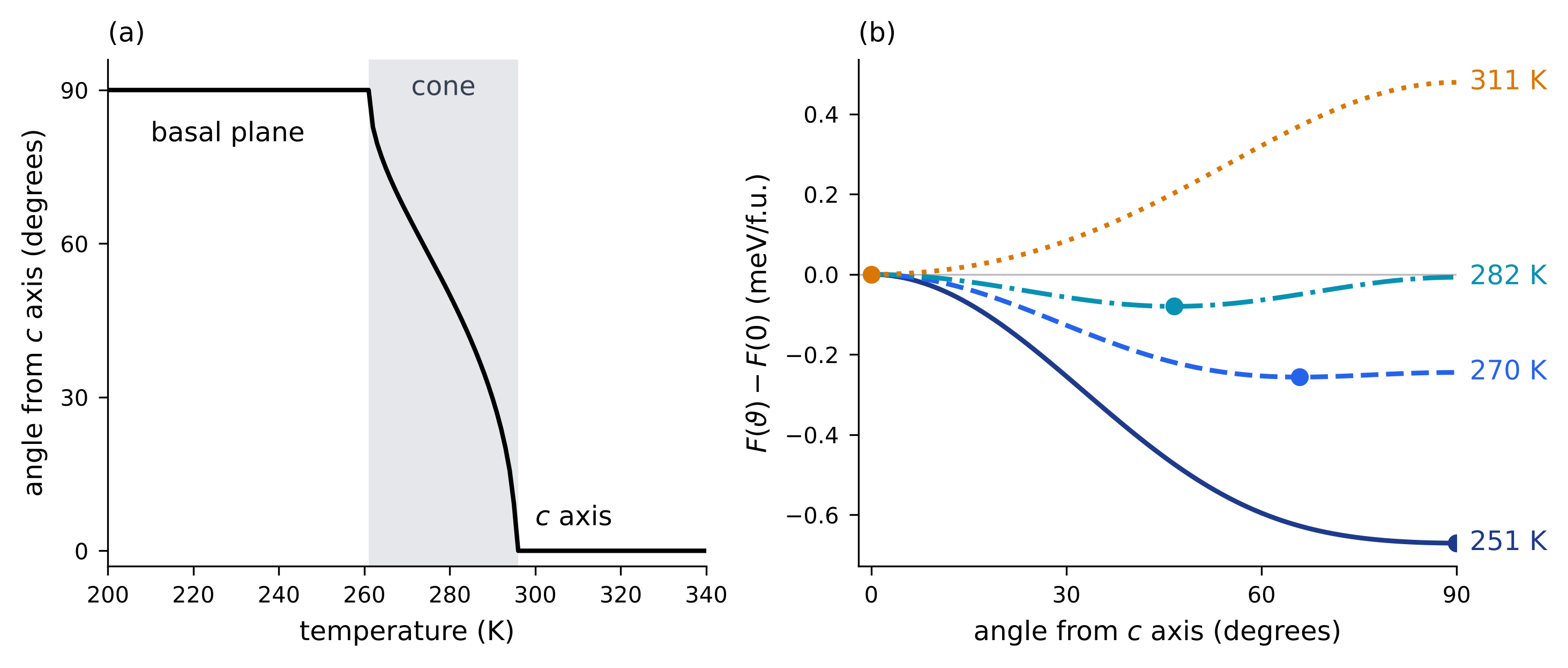}
\caption{Spin reorientation in NdCo$_5$ from Eqs.~(\ref{eq:F}) and~(\ref{eq:mT}). (a) Equilibrium angle from $c$. The shaded interval (261--296~K) marks the easy cone. (b) Free energy in the $ac$ plane relative to the axial value at each temperature. Dots mark the minima.}
\label{fig:ndrot}
\end{figure*}

Higher powers of $\sin\vartheta$ in the free energy stabilize the cone in Fig.~\ref{fig:ndrot}. At 282~K the axial and basal-plane free energies are equal, but the minimum lies $46^\circ$ from $c$, 0.076~meV/f.u.\ below both. With $T_C=910$~K~\cite{pourovskii20} the free-energy minimum leaves the basal plane at 261~K and reaches the axis at 296~K, compared with 232 and 282~K measured. At each boundary the curvature of the free energy with respect to the angle changes sign.

\subsection{Valence anisotropy and correlation on Co}\label{sec:valence}
In TbCo$_5$ and DyCo$_5$ the 4f anisotropy favors the basal plane and dominates at low temperature. On heating it weakens relative to the valence anisotropy, which favors the $c$ axis. An increase of $K_{\rm val}$ by 10\% lowers the temperature at which the moment reaches $c$ by 30~K in TbCo$_5$, 20~K in DyCo$_5$, 15~K in NdCo$_5$ and PrCo$_5$ and 10~K in HoCo$_5$. The calculated $K_{\rm val}$ depends on the width of the occupation function in the band-energy sum, which adds an uncertainty of about 0.3~meV/f.u.\ (Appendix~\ref{app:details}).

In YCo$_5$ and LaCo$_5$, GGA underestimates the Co orbital moment and its contribution to $K_{\rm val}$~\cite{nguyen18}. Including $U$ and $J$ on Co also shifts the 3d bands and changes the charge density that produces the CF at the rare-earth site.

With $U=1.9$~eV and $J=0.8$~eV on Co the total $A_2^0\rl{2}$ changes by $-82$~K in NdCo$_5$ and by $-100$~K in DyCo$_5$ (Appendix~\ref{app:u}). The reorientation temperatures then increase by 35 and 70~K, and the agreement with experiment becomes worse. We therefore include $U$ on Co in the calculation of $K_{\rm val}$ and use the charge density without $U$ for the CF.

\section{Comparison with the yttrium-analogue method}\label{sec:ps}
Patrick and Staunton~\cite{patrick19} used the projector augmented-wave method in LSDA to calculate the valence potential of YCo$_5$. They integrated this potential, including XC, against the 4f charge density of the rare-earth ion. Their Table~2 lists both spin channels. In Table~\ref{tab:ps} we use the first (spin-up) entry in each pair. Changing to our basal-plane axes reverses the sign of $A_6^6$. The rank-4 and axial rank-6 parameters agree with ours within 10~K. The largest difference is in $A_2^0\rl{2}$. The spin-up values are $-402$~K for SmCo$_5$ and $-421$~K for NdCo$_5$. Our first-order PBE values are $-294$ and $-245$~K, and with screened exchange they are $-219$ and $-156$~K. For the aspherical 4f charge of Sm and Nd, Patrick and Staunton select the spin-down values, $-400$ and $-415$~K, respectively. The two spin-resolved DFT+Hubbard-I values for SmCo$_5$ quoted in Ref.~\cite{patrick19}, $-313$ and $-262$~K, are close to our first-order PBE value.

We attribute the difference in the axial field to the valence states of Y, which differ from those of Sm and Nd. The 4f density in the XC functional is not its origin: omitting the spherical 4f density from the functional changes our rank-2 coefficients by less than 10~K for every R.

Table~\ref{tab:ps} compares the anisotropies obtained with each set of CF parameters for the same exchange field, valence anisotropy and treatment of $J$ mixing. For SmCo$_5$ the parameters of the Y analogue overestimate $K_1$ by 53\% at 4~K, and the PBE parameters by 26\%. With the screened parameters $K_1$ is 8\% and 13\% above experiment at 4 and 300~K.

For NdCo$_5$ the stronger axial field of the Y analogue gives the observed easy plane without covalent terms. The reorientation begins at 250~K and ends at 310~K, compared with the measured 232 and 282~K. The first-order in-plane rank-6 field is, however, much smaller than that inferred from DFT+Hubbard-I and neutron scattering~\cite{pourovskii20,passos23}. When Patrick and Staunton~\cite{patrick19b} used their own exchange field and Co anisotropy, the reorientation began at 214~K and ended at 285~K. Their $K_1$ for SmCo$_5$ exceeded experiment by 23\% at 0~K.

For PrCo$_5$, Patrick and Staunton~\cite{patrick19b} found an easy plane, a cone above 235~K and an easy axis above 297~K. The measured low-temperature cone angle is 23$^\circ$ and the moment reaches $c$ at 115~K (Fig.~\ref{fig:theta}). Our first-order PBE parameters with the PBE exchange field give a similar result, an easy plane and an axis above 270~K (Table~\ref{tab:model}). The observed cone is obtained only with screened exchange, which reduces $A_2^0\rl{2}$ to $-77$~K.

\begin{table*}[t]\centering\small
\caption{Effect of the first-order CF parameters (K) on the easy direction and anisotropy. For each compound only the CF parameters vary between calculations, and the LSDA exchange field and the valence anisotropy of Table~\ref{tab:field} are used. The rows labeled Patrick--Staunton use the spin-up coefficients of Ref.~\cite{patrick19} with $A_6^6$ expressed in our axes. The two $T_{\rm SR}$ values give the onset and completion of reorientation; a single value gives the completion. The last two columns give $K_1$ in MJ\,m$^{-3}$ at 4 and 300~K. The experimental $K_1$ values are quoted in Ref.~\cite{patrick19b}. The measured Nd reorientation temperatures are those of Table~\ref{tab:model}.}
\label{tab:ps}
\begin{ruledtabular}\begin{tabular}{llrrrrlrr}
 & CF parameters & $A_2^0\rl{2}$ & $A_4^0\rl{4}$ & $A_6^0\rl{6}$ & $A_6^6\rl{6}$ & low $T$, $T_{\rm SR}$ (K) & $K_1$(4) & $K_1$(300)\\\hline
Sm & this work, PBE & $-294$ & $-21$ & 7 & 176 & axis & 37.0 & 24.1\\
 & this work, screened exchange & $-219$ & $-20$ & 5 & 156 & axis & 32.0 & 20.2\\
 & Patrick--Staunton~\cite{patrick19} & $-402$ & $-30$ & 5 & 137 & axis & 45.2 & 29.5\\
 & measured & & & & & axis & 29.5 & 17.9\\\hline
Nd & this work, PBE & $-245$ & $-28$ & 9 & 253 & cone 67$^\circ$, 220 & & \\
 & this work, screened exchange & $-156$ & $-28$ & 9 & 270 & cone 59$^\circ$, 165 & & \\
 & Patrick--Staunton~\cite{patrick19} & $-421$ & $-36$ & 6 & 174 & plane, 250/310 & & \\
 & measured & & & & & plane, 232/282 & & 
\end{tabular}\end{ruledtabular}
\end{table*}

\section{Discussion}\label{sec:disc}
\subsection{Multiplet energies and spectroscopy}
A neutron that excites the ion from $i$ to $j$ loses energy $\hbar\omega=E_j(\vartheta)-E_i(\vartheta)$. In Figs.~\ref{fig:smlevels} and~\ref{fig:ndlevels} this is the separation of two levels at the same field angle. At low temperature nearly all ions occupy the ground state. On heating, transitions from thermally populated states also contribute. In the dipole approximation their intensities depend on the initial population and on the matrix elements of $\mathbf L+2\mathbf S$ perpendicular to the scattering vector. Some levels therefore give little or no observable intensity.

The common energy zero of the figures shows how each level shifts as the field rotates from $c$ to $a$. Subtracting the ground-state energy at each angle would leave all neutron excitation energies unchanged but remove the ground-state anisotropy from the plots. In SmCo$_5$ the first transition is dipole allowed for both directions. The measured 31~meV peak~\cite{tils99} tests the axial gap. For rotation at fixed exchange-field magnitude, the predicted shift of this line is $-14.9$~meV (Sec.~\ref{sec:smspec}).

In NdCo$_5$ the moment lies in the basal plane at 5~K and along $c$ at 300~K. The neutron spectra~\cite{passos23} reflect changes in the magnitude and direction of the exchange field as well as in the populations of the initial states. To isolate the angular dependence, one could rotate the magnetization of a single crystal at fixed temperature with an applied field. Comparing the measured gaps with Figs.~\ref{fig:smlevels} and~\ref{fig:ndlevels} would require the actual magnetization direction and the Zeeman energy in the applied field. The fields of 321 and 389~T in the figures represent exchange with Co. Magnetic torque probes the angular derivative of the total free energy, including the valence term.

Resonant inelastic x-ray scattering can also resolve excitations within a fixed 4f configuration. At the Sm $M_5$ edge in SmB$_6$, measurements of a higher $4f^5$ multiplet yielded the splitting of the ground multiplet~\cite{amorese19}. Photoemission leaves $n-1$ electrons in the 4f shell and inverse photoemission leaves $n+1$~\cite{lang81}. Those final states enter the hybridization calculation through the removal and addition thresholds. They lie outside the spectra plotted here.

\subsection{Crystal fields and magnetic anisotropy}
The upper neutron peak in SmCo$_5$ is much more sensitive to the spin--orbit constant than the lower peak (Table~\ref{tab:smspec}). With $\zeta_{4f}=1170$~cm$^{-1}$~\cite{binnemans96}, the projection $\lambda=\zeta_{4f}/5$ gives a free-ion gap of 101.5~meV. At fixed exchange and crystal fields the lower line then moves from 31.8 to 31.0~meV, whereas the upper line moves from 166.4 to 147.8~meV. The lower line thus constrains the splitting within $^6H_{5/2}$ almost independently of the spin--orbit constant.

In NdCo$_5$ either a stronger axial field, as in the Y analogue, or a stronger in-plane field from 4f--valence hybridization can stabilize the observed easy plane. The neutron fits favor a large in-plane field but constrain the axial field less tightly~\cite{passos23}. We obtain $A_2^0\rl{2}$ between $-156$~K with screened exchange and $-256$~K from the total energies, compared with $-313$~K from the calculation with a Hubbard correction on Co (Table~5.5 of Ref.~\cite{boust22}). With the covalent terms the neutron energies and the reorientation temperatures are described with the smaller axial field.

With the exchange field of a 4f shell in the core the calculated reorientation temperatures of the heavy rare-earth compounds are too high. The reduction of the field required by experiment is not the same for all compounds. With the CF of the model, the measured temperatures correspond to 0.91 and 0.95 of the LSDA field in PrCo$_5$ and NdCo$_5$ and to 0.69--0.84 in TbCo$_5$, DyCo$_5$ and HoCo$_5$. Hybridization explains most of this difference. It reduces the field of the heavy rare earths by 16--22\%, and for TbCo$_5$ a part of the required reduction remains unexplained. The CF accounts for some of it. With the parameters from the total energies the moment of TbCo$_5$ reaches $c$ at 470~K instead of 510~K. A single factor applied to the whole series would worsen the results for the light rare earths.

The accuracy of the axial CF differs between the two halves of the series. From Tb to Er two determinations of $A_2^0\rl{2}$ agree within 32~K, the pseudopotential value with screened exchange and the value from all-electron total energies with the 4f electrons in the valence (Table~\ref{tab:scr}). The reorientation temperatures of these compounds are then controlled by the exchange field and by $K_{\rm val}(T)$. For Pr, Nd and Sm the calculated values range from $-77$, $-156$ and $-219$~K with screened exchange to $-186$, $-256$ and $-348$~K from the total energies. The measured anisotropies of PrCo$_5$ and SmCo$_5$ are described by the values at the weak end of this range. The pseudopotentials are not the origin of this range. With the correction of Eq.~(\ref{eq:onec}) they agree with the all-electron calculation within about 10~K for all elements except Tm (Sec.~\ref{sec:first}).

Three points remain open for the light rare earths. The screened exchange reduces $|A_2^0\rl{2}|$ by 46--56~K, but the same interaction overestimates the exchange field. The rank-2 hybridization is contained in the total energies, and its size depends on the position of the 4f levels. The first-order term is sensitive to the tail of the 4f function. The CF of the light rare earths can be regarded as predicted only when the treatment of the 4f--valence exchange is tested on the exchange field and the 4f levels of each compound are known.

The hybridization effects depend on the thresholds $\Delta_\pm$ in Eq.~(\ref{eq:heff}) and on the 4f gap in LSDA+$U$. The elemental thresholds used here can be compared with calculations for the corresponding metals~\cite{herbst78}. Calculating $\Delta_\pm$ for each compound would test whether they explain the remaining deviation in TbCo$_5$.

In TbCo$_5$ and DyCo$_5$, a weaker exchange field and a stronger easy-axis valence anisotropy both lower the reorientation temperature. The measured temperature alone cannot distinguish the two effects. GdCo$_5$ provides an independent test of the exchange field. A thermal model using the exchange interactions of Ref.~\cite{companion} could provide an independent estimate of $B_{\rm ex}(T)$.

\subsection{Treatment of the 4f shell}
The calculations of this work use four descriptions of the 4f shell. In all of them the shell remains in its Hund's-rule LS term. States of other terms lie at much higher energies, set by the intra-atomic Coulomb interaction, and play no role. The descriptions differ in the treatment of spin--orbit coupling within the term, in the states that they can represent and in what they require from the band calculation.

The spherical core with the full spin $S$ is the simplest one. It is defined by the occupation and by the first Hund's rule, so it is the same for every compound, moment direction and temperature, and one pseudopotential per element is sufficient. It gives the potential for the CF, and its exchange field differs by at most 1.4\% from that of a core with the spin of $|J,J\rangle$ (Table~\ref{tab:corespin}). It does not give the 4f moment. For the light rare earths its spin moment exceeds that of the ion, and the 4f magnetization must be taken from the single-ion model.

The spherical core with the spin moment of the state $|J,J\rangle$ also takes the second and third Hund's rules into account. It has the spin moment of the free-ion ground state and is the appropriate choice when the calculated quantity is linear in the 4f spin, as is the anisotropy of the exchange field in Eq.~(\ref{eq:kval}). The ion in the crystal is, however, not in the state $|J,J\rangle$. In the ground states of PrCo$_5$, NdCo$_5$ and SmCo$_5$ the spin projection is 0.71, 0.86 and 0.88 of $S$ (Sec.~\ref{sec:inside}), compared with 0.80, 0.82 and 0.71 for $|J,J\rangle$, and it decreases with temperature. No single core represents the ion at all temperatures.

The many-electron state of the single-ion model removes this restriction. It contains the mixing of the $J$ multiplets by the exchange and crystal fields and the thermal population of excited levels, and it gives the spin and orbital moments and the charge multipoles of the shell. Its combination with fields from a calculation with a fixed core rests on two results. The exchange field does not depend on the spin of the core (Table~\ref{tab:corespin}), and $A_2^0\rl{2}$ changes by only 7--21~K when the 4f spin is reversed (Sec.~\ref{sec:inside}). The response of the valence electrons to the aspherical 4f charge is not included. It changes the electrostatic anisotropy by 1--5\% for most ions and by 11\% for Pr (Table~\ref{tab:si}).

With the 4f electrons in the valence, the hybridization of the 4f states and the relaxation of the 4f radial function enter the total energy to all orders. The potential of Eq.~(\ref{eq:w}) holds the shell in the required determinant. It fixes the state itself and not only its spin and orbital moments (Sec.~\ref{sec:con}). This description is restricted to a single determinant. For more than half filling the determinant is the state $|J,J\rangle$, and the total energies test the model directly (Sec.~\ref{sec:det}). For less than half filling it is not an eigenstate of $\mathbf J^2$, and the results depend on $U$ and on the constraining potential, by 15--20\% for the axial energy of SmCo$_5$. The multiplet structure and the temperature dependence are absent in both cases. We therefore use this description to test the CF and the hybridization terms and not to replace the single-ion model.

\section{Conclusions}
Magnetic 4f-core pseudopotentials combined with a single-ion crystal-field model give the temperature dependence of the 4f magnetization and anisotropy of a rare-earth magnet. The accuracy of the result is set by the crystal field and the exchange field taken from the band calculation. The same band calculations give the phase energies, so these properties can be included in a search for stable rare-earth magnets. Keeping the narrow 4f bands out of the valence calculation reduces the cost of relaxing competing structures and comparing magnetic states and defect configurations. The localized 4f spin polarizes the valence electrons through the XC potential. Both spin contributions and the orbital moment enter the magnetization. For the known RCo$_5$ structures the valence response gives the exchange interactions $J_{ij}$ used to estimate $T_C$~\cite{companion}.

Two ground-state calculations supply the fields for the single-ion model. The crystal field follows from the interaction of the 4f charge multipoles with the nonspherical potential. It requires f projectors in the pseudopotentials, the 4f function of the ion and the radial density of the spin channel carrying that charge. Reversing the 4f spin at fixed Co magnetization gives the exchange field. The model includes all allowed CF ranks and $J$ mixing.

The single-ion model supplies the thermal populations absent from ground-state DFT. We hold the crystal field fixed and scale the exchange field with the Co magnetization. Thermal averages of the ionic spin and orbital moments give the 4f magnetization, and the angular dependence of the free energy gives the 4f anisotropy. The same band calculations suffice for all temperatures and angles. A database for machine learning can therefore include these temperature-dependent properties alongside phase energies and ordering temperatures.

With the PBE functional both the crystal field and the exchange field are too strong, and the first-order results do not describe the spin reorientations. The errors must be corrected together. A crystal field that is too weak, for example from potentials without f projectors or from a coarse sampling of the Brillouin zone, can compensate an exchange field that is too strong and give apparent agreement for a single compound. Screened exchange between the 4f shell and the valence electrons and the LSDA exchange field are sufficient for SmCo$_5$ and PrCo$_5$. In NdCo$_5$ the rank-6 covalent term is necessary for the observed easy plane. In the heavy rare-earth compounds hybridization reduces the exchange field and has little effect on the crystal field. With these corrections the calculation gives the observed low-temperature easy axis, plane or cone in all compounds studied without parameters fitted to their magnetic data. The temperatures at which the moment reaches $c$ exceed the measured ones by 22--24\% in PrCo$_5$ and TbCo$_5$ and agree with them within 8\% in NdCo$_5$, DyCo$_5$ and HoCo$_5$. All-electron total energies with the 4f shell held in the Hund's-rule determinant by a potential on its orbitals confirm the CF of the heavy rare earths and the presence of a large in-plane hybridization term only in the light ones. For the light rare earths they give a stronger axial field than the model, and this part of the CF is uncertain by about 100~K.

For screening of new compounds the magnetic 4f-core calculation remains the starting point. The sign and the approximate size of the 4f anisotropy follow from the first-order crystal field. Reliable temperatures of spin reorientation require the corrected exchange field.

Neutron spectra test the spacings of the same $4f^n$ levels that determine the anisotropy. In SmCo$_5$ excited $J$ multiplets contribute to the low-temperature anisotropy through their admixture into the ground state. In NdCo$_5$ the first few excitations cost less energy along $c$ than in the basal plane. Their thermal occupation reduces the free-energy difference favoring the plane. The valence anisotropy then drives the rotation toward $c$, as it also does in TbCo$_5$ and DyCo$_5$.

To replace the elemental thresholds in the hybridization correction, we are calculating the 4f addition and removal spectra of the individual compounds using dynamical mean-field theory with a Hubbard-I solver.

\begin{acknowledgments}
Work at Ames National Laboratory was supported by the U.S. Department of Energy, Office of Science, Basic Energy Sciences, Materials Sciences and Engineering Division. Ames National Laboratory is operated for the U.S. Department of Energy by Iowa State University under Contract No. DE-AC02-07CH11358.
\end{acknowledgments}

\appendix
\section{Computational details}\label{app:details}
We use the lattice constants in Table~I of Ref.~\cite{patrick18}. For the heavy rare earths, some experimental lattice constants refer to Co-rich samples. The calculations retain the ideal RCo$_5$ stoichiometry. The magnetic 4f-core pseudopotentials include 11 valence electrons per rare-earth atom and two f projectors. The augmentation charges are pseudized at the norm-conserving radii of 1.3--1.8~bohr for Pr, Nd, Sm, Gd, Tb and Ho, at 1.25~bohr for Dy and at 1.2~bohr for Er and Tm. The ultrasoft radius of the 5p states is 1.9~bohr for Pr, Nd and Sm, 1.8~bohr for Gd and Dy, 1.7~bohr for Tb and Er, 1.6~bohr for Tm and 1.5~bohr for Ho. The Co pseudopotential has 17 valence electrons, including the 3s and 3p semicore electrons. For the CF calculations we use cutoffs of 45 and 480~Ry for the wave functions and density, a $10\times10\times11$ $k$-point mesh and Marzari--Vanderbilt smearing~\cite{marzari99} of 0.005~Ry, with no $U$ on Co. The PBE exchange field of Table~\ref{tab:cf} and the calculations of Table~\ref{tab:si} and Appendix~\ref{app:u} use a $6\times6\times7$ mesh and a smearing of 0.02~Ry. The partial waves in Eq.~(\ref{eq:onec}) are those of projector augmented-wave datasets generated with the reference configurations, energies and radii of the ultrasoft potentials. Their projectors and augmentation functions are identical to those of the ultrasoft potentials. The correction changes $A_4^0\rl{4}$ by 2--3~K and $A_6^6\rl{6}$ by at most 1~K.

We integrate the XC term within 4.5~bohr of the rare-earth nucleus using 80 radial and $24\times48$ angular points. In tests for NdCo$_5$ and TbCo$_5$, increasing the angular grid to $32\times64$ points changes the XC parameters by at most 0.2~K. Extending the integration radius to 5.0~bohr changes the XC part of $A_2^0\rl{2}$ by 2~K and that of $A_6^6\rl{6}$ by 4~K. The CF depends on the sampling of the Brillouin zone. For the 4f function of the crystal and without the correction of Eq.~(\ref{eq:onec}), $A_2^0\rl{2}$ of SmCo$_5$ is $-257$~K on the $6\times6\times7$ mesh with a smearing of 0.02~Ry, $-269$~K on the same mesh with 0.005~Ry, $-266$~K on $8\times8\times9$ points and $-277$~K on $10\times10\times11$ points. For TbCo$_5$ the values are $-273$, $-288$, $-289$ and $-303$~K. We estimate the remaining uncertainty from the sampling as about 10~K.

The all-electron LAPW calculations use a $6\times6\times6$ $k$-point mesh for the exchange field, the screened exchange and the total energies of Sec.~\ref{sec:det}, and $10\times10\times10$ points for the valence anisotropy. In SmCo$_5$ the screened-exchange contribution to $A_2^0\rl{2}$ inside the sphere changes from 148 to 150~K between $6\times6\times6$ and $10\times10\times10$ points. The LAPW electrostatic term of Sec.~\ref{sec:first} was calculated with Fermi--Dirac occupations of width 0.001~Ha. With a width of 0.0025~Ha it is less negative by 12~K in SmCo$_5$ and by 15~K in TbCo$_5$. The band-energy sum for $K_{\rm val}$ uses Fermi--Dirac occupations with a width of 0.001~Ha. With widths of 0.0005 and 0.002~Ha $K_{\rm val}$ is 4.9--5.2 and 4.1--4.2~meV/f.u., and $\alpha$ is larger by a factor of 1.3 and smaller by a factor of 0.6, respectively. The exchange fields with hybridized 4f states of TbCo$_5$ and DyCo$_5$ change by less than 2~T between $6\times6\times6$ and $10\times10\times10$ points. The constraining potential in the LSDA+$U$ calculations has $D=8.2$~eV (0.3~Ha) unless stated otherwise. The 4f occupation matrix is that of the rare-earth sphere of radius 2.6~bohr. The calculations of Table~\ref{tab:con} with other values of $D$ and with the moment constraint continue from the converged state with $D=8.2$~eV. Without the constraining potential, and with the values of $U$ given in Sec.~\ref{sec:bexmethod}, the gap between the highest occupied and the lowest empty 4f level is 4.96, 5.90, 6.78 and 6.52~eV for Tb, Dy, Ho and Er. The sums of the measured thresholds are 4.99, 5.67, 6.82 and 6.85~eV~\cite{lang81}. The calculations with rotated 4f spins end with fluctuations of the total energy of $10^{-6}$~Ha. The total energies of Sec.~\ref{sec:det} use occupations of width 0.002~Ha. For each direction of the moment the state of the heavy rare earths without the constraining potential is obtained by a calculation with this potential followed by a continuation without it. Repeating the procedure for the moment along $a$ reproduces the energy within 0.04~meV.

In the hybridization calculation the 4f pseudization radii are 1.4 and 2.1~bohr. For Tm we use 1.2 and 1.6~bohr for 5p and 1.6 and 2.0~bohr for 5d. At $U_{\rm f}=6$~eV, the 4f shells of Sm, Er and Tm relax away from the Hund's-rule configuration. We therefore use $U_{\rm f}=8$~eV for these three ions and 6~eV for the others. We scale the atomic Slater integrals by 0.8 and evaluate the hybridization function with Löwdin projections and a broadening of 0.01~Ry. Halving or doubling the broadening changes the covalent CF by up to 15\%.

\section{\texorpdfstring{Hubbard $U$ on Co}{Hubbard U on Co}}\label{app:u}
A Hubbard correction on Co with $U=1.9$~eV and $J=0.8$~eV, used as $U-J$, makes $A_2^0\rl{2}$ more negative and has little effect on the higher ranks (Table~\ref{tab:u}). To obtain the reorientation temperatures we add the change of the CF parameters to the values of the hybridized calculation in Table~\ref{tab:model}. The completion of reorientation shifts from 295 to 330~K for NdCo$_5$ and from 380 to 450~K for DyCo$_5$. The measured temperatures are 282 and 352~K, respectively.
\begin{table*}[t]\centering\small
\caption{Dependence of the first-order CF parameters in PBE and of the reorientation temperatures (K) on the Hubbard correction on Co. The CF parameters of this table were calculated on the $6\times6\times7$ mesh with a smearing of 0.02~Ry. The model adds their change to the CF of the hybridized calculation of Table~\ref{tab:model}. The two temperatures give the onset and completion of reorientation. The experimental values are the same as in Table~\ref{tab:model}.}
\label{tab:u}
\begin{ruledtabular}\begin{tabular}{llrrrll}
R & Co & Hartree $A_2^0\rl{2}$ & $A_2^0\rl{2}$ & $A_6^6\rl{6}$ & model (K) & measured (K)\\\hline
Nd & PBE & $-$368 & $-$220 & 249 & 260/295 & 232/282\\
Nd & PBE+$U$ & $-$472 & $-$302 & 249 & 300/330 & 232/282\\
Dy & PBE & $-$461 & $-$342 & 209 & 360/380 & 300/352\\
Dy & PBE+$U$ & $-$554 & $-$442 & 204 & 435/450 & 300/352
\end{tabular}\end{ruledtabular}
\end{table*}

\end{document}